\documentclass[journal]{IEEEtran}
\usepackage{amsmath,amssymb,graphicx,xcolor,booktabs,array}
\usepackage[backend=biber,defernumbers=true,sorting=none,style=ieee]{biblatex}
\newcommand{\blueadd}[1]{{\color{black}#1}}
\newcommand{\redadd}[1]{{\color{black}#1}}
\begin{document}
\setcounter{dbltopnumber}{2}
\setcounter{totalnumber}{4}
\renewcommand{\dbltopfraction}{0.95}
\renewcommand{\textfraction}{0.05}
\renewcommand{\dblfloatpagefraction}{0.75}
\title{\redadd{Finite-Record Debiased Whittle Estimation of Polarimetric and Doppler Moments for Alternating-Polarization Weather Radar}}
\author{Jonas~Heylen,~\IEEEmembership{Student Member,~IEEE,}
Tworit~Dash,~\IEEEmembership{Member,~IEEE,}
Yanki~Aslan,~\IEEEmembership{Member,~IEEE,}
and~Alexander~Yarovoy,~\IEEEmembership{Fellow,~IEEE}
\thanks{This work is supported by the National Growth Fund through the Dutch 6G flagship project “Future Network Services”.}
\thanks{Jonas Heylen was a researcher at the Microwave Sensing, Signals and Systems (MS3) group at the Delft University of Technology (e-mail: J.Heylen@tudelft.nl), now with  Bank Van Breda, Antwerp, Belgium (e-mail: jonas.heylen55@gmail.com).}
\thanks{Tworit Dash, Yanki Aslan, and Alexander Yarovoy are with the Microwave Sensing, Signals and Systems (MS3) group at the Delft University of Technology, Delft, The Netherlands (e-mail: t.k.dash@tudelft.nl; y.aslan@tudelft.nl; a.yarovoy@tudelft.nl).}
}
\maketitle
\begin{abstract}
\blueadd{The problem of estimating polarimetric and Doppler moments from short alternating horizontal--vertical weather-radar records is addressed. Pulse-pair estimators obtain these moments from a few sample correlations, while conventional spectral estimators use moments of the measured Doppler spectrum. Both provide low-cost processing, but short records and the time separation between polarizations limit their precision, particularly for broad spectra and weak echoes. Fitting the full signal covariance uses the expected relation between all samples, at the cost of repeated large-matrix calculations. Therefore, a computationally efficient maximum-likelihood estimator based on a finite-record Whittle approximation is proposed. The formulation retains the one-pulse offset between polarizations and their cross-covariance through small two-channel covariance matrices at each Doppler frequency. A hybrid form combines pulse-pair estimates of horizontal power and differential phase with a likelihood fit of the remaining moments. Several mutually incoherent records can be processed jointly when they share common weather parameters. Simulations quantify the moment-dependent balance between accuracy and computation: for 16-pulse records at 5 dB signal-to-noise ratio, the hybrid estimator using 32 records reduces velocity and width errors by approximately 48\% and 68\%, respectively, relative to averaging pulse-pair estimates. A moving five-cell implementation produces complete plan position indicator maps from measured X-band radar data, providing locally averaged estimates without increasing the coherent dwell.}
\end{abstract}

\section{Introduction}\label{sec:introduction}
\IEEEPARstart{P}{olarimetric} Doppler weather radars measure the intensity and motion of precipitation and help distinguish between hydrometeor types. Horizontal reflectivity describes the strength of the returned echo, while differential reflectivity, copolar correlation, and differential phase provide information about the particles and their propagation path. Mean Doppler velocity describes the mean radial motion, and Doppler width describes the spread of radial velocities within the resolution volume \cite{Bringi_Chandrasekar_2001,Doviak_Zrnic_1993}. Retrieving these variables accurately from a short dwell is important when the radar must update a large atmospheric volume rapidly.

\redadd{The two common polarization modes transmit horizontal (H) and vertical (V) polarization either simultaneously or alternately. Simultaneous horizontal--vertical (SHV) transmission illuminates the same resolution volume with both nominal polarizations on each pulse. Alternating horizontal--vertical (AHV) transmission excites only one nominal polarization at a time, with the H and V copolar observations separated by one pulse interval. Separating the transmissions avoids the simultaneous superposition of returns from the two intended transmit polarizations in each receive channel. This is useful when finite polarization isolation would otherwise mix these returns \cite{XPL_requirements,Weber2021_PPAR_review,Palmer2022_PPAR_review}. It does not make the antenna fields perfectly orthogonal or remove leakage in the transmit and receive paths. Receiving both polarizations on each pulse also makes copolar and cross-polar measurements available for separate calibration procedures \cite{Moiseev_polarimetric_cal}; AHV operation alone is not a per-pulse calibration. Its estimation difficulty is the time separation: motion reduces the measured H--V correlation, increasingly so as Doppler width grows, and this loss must be distinguished from the decorrelation caused by the hydrometeors themselves.}

\blueadd{Pulse-pair (PP) processing estimates the radar moments from a few sample correlations and remains attractive because of its low computational cost \cite{Zrnic_PP}. Discrete Fourier transform (DFT) moment processing instead obtains the moments from the measured Doppler spectrum. Both approaches are straightforward to apply over a complete radar scan, but short records provide noisy correlation estimates and limited spectral resolution. Additional correlation lags can improve selected moments \cite{GMLE,GMLE_AHV_SW,GMLE_AHV_multi}. Averaging can also reduce fluctuations, although a longer dwell slows the scan and a wider spatial average reduces resolution. These limitations motivate an estimator that uses the expected relation between all samples available in a short record.}

\blueadd{Maximum-likelihood estimation (MLE) provides this possibility by fitting a model of the weather echo and receiver noise. The full complex Gaussian process (CGP) likelihood retains the complete finite-record covariance and serves as the model-based accuracy reference. Its main computational burden is the repeated covariance factorization required during the parameter search. Frequency-domain likelihoods reduce this cost by treating different Doppler bins as independent \cite{Levin1965,Whittle_debiased}. The parametric spectrum estimator developed in \cite{Dash_parametric_estimation} includes the finite observation time in the expected spectrum and processes several incoherent records. For AHV measurements, the extension must also retain the H--V cross-spectrum and the one-pulse offset between the two copolar sequences. Fitting two separate power spectra would discard this polarimetric information.}

\blueadd{We formulate the AHV likelihood using a $2\times2$ covariance matrix at each Doppler bin. Each matrix contains the expected H and V powers and their complex cross-covariance. These quantities follow from finite-record correlation sums and can be evaluated with fast Fourier transforms (FFTs). The resulting Whittle formulation keeps more of the signal model than PP or DFT moment processing, while avoiding the full CGP covariance calculation. A hybrid form further reduces the numerical search by retaining the PP estimates of horizontal power and differential phase. Thus, the aim is to approach the accuracy of full-covariance estimation at a cost suitable for processing many radar cells, rather than to assume that the Whittle approximation is more accurate than the full likelihood.}

\redadd{This temporal sampling problem arises in AHV operation whether the antenna is mechanically or electronically scanned. The development therefore concerns moment estimation from calibrated AHV records, rather than correction of an antenna's polarization response. The measured-data assessment uses the mechanically scanned MESEWI radar. In this paper, we do not study a polarimetric phased array (PPAR) architecture, as it requires its own polarization calibration strategy. However, the idea can easily be extended to a PPAR with a signal model that includes not just point estimates of the dual-pol Doppler parameters at one location in space, but also the full angular profiles of those parameters. We have shown that it is possible to use a single pol architecture for phased arrays, treating the Doppler parameter profiles as vector parameters in angle space \cite{lamb}.}

\blueadd{The main contributions of this paper are:
\begin{itemize}
\item A finite-record AHV Whittle likelihood that retains the polarimetric cross-covariance and alternating sample times, together with an FFT evaluation of its frequency-bin covariance matrices.
\item A joint formulation for $L$ short, mutually incoherent records with common polarimetric and Doppler parameters. The comparison with record-wise averaging separates the benefit of additional records from the benefit of fitting their common parameters.
\item A hybrid PP--Whittle estimator and a moving range-window implementation. Simulations quantify its moment-dependent accuracy relative to PP and full CGP estimation, while matched measured-data maps show the effect of using nearby cells without increasing the coherent dwell.
\end{itemize}}

\blueadd{The main body of the paper is organized as follows. Section~\ref{sec:background_motivation} explains the relation to conventional and parametric radar processing. Section~\ref{sec:methodology} develops the signal model and likelihoods. Section~\ref{sec:Sim_results} compares their estimation errors and computational cost. Section~\ref{sec:measurements} applies the moving estimator to real-radar-derived data, and Section~\ref{sec:conclusion} summarizes the findings.}

\section{Background and Motivation}\label{sec:background_motivation}
\blueadd{Doppler and polarimetric moments describe the motion and scattering properties of the hydrometeors within a radar resolution volume. The estimators used to retrieve them differ in how much structure they assume for the received signal. Non-parametric spectral methods estimate the Doppler spectrum without prescribing its shape and then derive the required moments. Parametric methods instead describe the echo by a small set of unknown quantities and fit the corresponding signal model to the observations. Between these descriptions, conventional correlation-based methods obtain individual moments directly from selected sample correlations. PP processing belongs to this last group: it avoids a joint numerical fit, although particular formulas, notably those for Doppler width, still depend on assumptions about the spectral shape. This distinction separates the use of a model from the choice to process the data in the time or frequency domain.}

\blueadd{PP processing links the measured auto- and cross-correlations to the radar moments. In AHV operation, successive samples in one copolar channel are separated by two transmitted pulses, whereas the nearest H--V samples are separated by one pulse. Mean velocity is inferred from correlation phase, whereas Doppler width is inferred from the decay of correlation magnitude with lag. A broad Doppler spectrum therefore weakens the available correlations, particularly the same-polarization lag used for width estimation. With a short dwell, a small error in this weak sample correlation can become a large error after taking the logarithm required by the width formula. The H--V correlation must also be corrected for temporal decorrelation before it can represent the lag-zero copolar correlation of the hydrometeors. Multi-lag methods exploit the fact that the useful lag combination depends on the echo characteristics \cite{GMLE,GMLE_AHV_SW,GMLE_AHV_multi}. Their low cost remains an important advantage for scanning radars. The hybrid width estimator in \cite{GMLE_AHV_SW} selects between conventional and multi-lag estimates using predicted width and thresholds that depend on signal-to-noise ratio. Here, the hybrid construction retains PP power and phase and fits the other four moments jointly with a likelihood; it does not select between width formulas.}

\blueadd{Spectral polarimetry uses the Doppler power spectral density (PSD) and cross-spectrum to describe how the polarimetric response varies with velocity \cite{Russchenberg_spectral_polarimetry}. It can represent asymmetric spectra and several velocity components without imposing one Gaussian shape. The price is the statistical variability of the spectral estimates, particularly when few pulses are available \cite{data_quality_spectral_polarimetry,error_characterization_spectral_polarimetry}. DFT moment processing sums these measured spectra, whereas a parametric spectral likelihood fits an expected spectral shape to them. A longer dwell or an average of several spectra reduces this variability, but the former slows volume updates and the latter requires either additional time or a larger spatial neighborhood. Spectral polarimetry is therefore particularly informative when sufficient averaging is available; its flexibility alone does not ensure precise bulk moments from a short scanning dwell. Using a DFT in the likelihood calculation does not make these two estimators equivalent.}

\blueadd{Parametric methods use a more restricted signal description. The time-domain approach in \cite{PTDM_Nguyen_Moiseev} fits the covariance of the received sequence and also allows clutter to be represented. The single-polarization approach in \cite{Dash_parametric_estimation} fits the expected finite-record spectrum. The debiased Whittle formulation in \cite{Whittle_debiased} similarly replaces the ideal spectrum by the expected periodogram to account for finite-record effects. These methods retain information about the assumed weather spectrum that is not used by a small set of PP lags. The fitted model links power, spectral width, and correlation across the available samples, so information from more than the selected PP lags can contribute to each estimate. This is the attraction of parametric processing for short records. Its accuracy nevertheless depends on how well that spectrum describes the received echo; a more restrictive model can reduce random fluctuations while introducing error when the assumed shape is inadequate.}

\blueadd{Here, the H and V returns share one Gaussian Doppler shape but can have different powers, a differential phase, and a copolar correlation below one. This description is appropriate for a resolution volume dominated by one precipitation-motion component. Multiple components, residual clutter, and strong velocity gradients can depart from the model. Within this setting, the full CGP likelihood uses all modeled time correlations. The Whittle approximation retains the covariance within each H--V frequency pair and neglects covariance between different frequencies. The hybrid form then limits the fit to the moments for which the simulations show a useful improvement. These choices define the accuracy--computation trade-off examined below.}

\redadd{Table~\ref{tab:estimator_overview} distinguishes the estimator families and the two ways of using several records. Here $M=2N$ denotes the number of alternating pulses, giving $N$ samples in each copolar channel, and $L$ is the number of short records. The six retrieved parameters are horizontal power $P_h$, differential reflectivity $Z_{DR}$, copolar correlation $\rho_{HV}$, differential phase $\phi_{DP}$, normalized mean velocity $\mu_{fn}$, and normalized width $\sigma_{fn}$. Joint processing changes how the observations are combined, not which weather parameters are defined. DFT moment processing is included to clarify this distinction; the numerical accuracy comparisons use PP and the likelihood-based estimators.}

\begin{table*}[!t]
\centering
\caption{\redadd{Estimator overview. Cost orders exclude initialization and refer to one candidate likelihood evaluation, except for PP and DFT, which require no iterative fit.}}
\label{tab:estimator_overview}
\small
\setlength{\tabcolsep}{4pt}
\renewcommand{\arraystretch}{1.18}
\redadd{\begin{tabular}{>{\raggedright\arraybackslash}p{0.14\textwidth}>{\raggedright\arraybackslash}p{0.23\textwidth}>{\raggedright\arraybackslash}p{0.18\textwidth}>{\raggedright\arraybackslash}p{0.35\textwidth}}
\toprule
Estimator & Parameters fitted numerically & Leading cost & Main assumptions and retained information\\
\midrule
PP & None; six moments obtained from sample correlations & $O(M)$ per record & Selected auto- and cross-correlation lags; spectral-shape assumptions for width and AHV decorrelation correction.\\
DFT moments & None; moments obtained from measured spectra & $O(N\log N)$ per record & No prescribed spectral shape; finite spectral resolution and noise treatment affect the retrieved moments.\\
Full CGP & All six parameters & $O(M^3)$ per record & Proper Gaussian echo with the complete finite-record covariance and known noise powers.\\
Whittle & All six parameters & $O(N\log N)$ per record & Same signal model; retains each H--V frequency-pair covariance, neglecting covariance between different bins.\\
Hybrid Whittle & $Z_{DR},\rho_{HV},\mu_{fn},\sigma_{fn}$; PP fixes $P_h,\phi_{DP}$ & $O(N\log N)$ per record & Whittle assumptions; uncertainty in the fixed PP estimates still affects the fit.\\
Record-wise average & Separate fits, if needed, followed by moment averaging & $L$ separate record calculations & No common-parameter likelihood; averages reported units and uses circular averaging for phase.\\
Joint full CGP & One common six-parameter vector & $O(M^3+LM^2)$ & Common covariance and independent records; one factorization reused for $L$ triangular solves.\\
Joint Whittle / hybrid & One common six- / four-parameter vector & $O(N\log N)$ after accumulation & Common covariance and noise; bin products accumulated over $L$ records. Independence is approximate for measured neighboring range bins.\\
\bottomrule
\end{tabular}}
\vspace{3pt}
\parbox{0.94\textwidth}{\footnotesize\redadd{The likelihood costs use the FFT and reused-factor implementations described in Section~\ref{subsec:timing}. Joint Whittle preprocessing costs $O(LN\log N)$ and is performed once. A full-CGP implementation can instead accumulate the matrix $\mathbf Q$ in Section~\ref{subsec:joint_records} once at $O(LM^2)$ cost, leaving $O(M^3)$ work per trial. Complete optimization multiplies the trial cost by the number of objective evaluations, which is not fixed by these orders.}}
\end{table*}

\section{Signal Model and Estimation}\label{sec:methodology}
\redadd{The development follows the path from the received voltages to a fitted set of radar moments. Section~\ref{subsec:signal_model} first specifies the alternating sample times and signal assumptions. Section~\ref{subsec:covariance_model} then expresses the covariance in terms of the polarimetric and Doppler parameters. This gives the full likelihood in Section~\ref{subsec:likelihood}, from which Section~\ref{subsec:whittle} obtains the finite-record Whittle approximation. Section~\ref{subsec:optimization} describes the hybrid fit and numerical search, and Section~\ref{subsec:joint_records} extends the likelihood to several short records. Finally, Section~\ref{subsec:simulation_method} explains how matched realizations and theoretical-variance references are obtained from the same covariance model.}

\blueadd{\subsection{AHV Signal Model}\label{subsec:signal_model}
An AHV radar alternates the transmitted polarization from one pulse to the next and receives the return in separate H and V channels. Four voltage sequences can therefore be distinguished according to the transmitted and received polarizations. The HH and VV sequences are copolar, whereas HV and VH are cross-polar. The polarimetric and Doppler moments considered here are retrieved from the two copolar sequences. Cross-polar measurements provide complementary information about coupling and calibration \cite{Moiseev_polarimetric_cal}, but are not inputs to the present estimator.

\redadd{The input HH and VV voltages are treated as calibrated copolar observations, with residual cross-polar leakage assumed negligible relative to the weather echo and receiver noise. Channel gain and phase calibration and polarization-leakage correction are distinct operations: a scalar gain correction cannot, in general, remove mixing between polarization channels. Neither the full CGP likelihood nor its Whittle approximation estimates such mixing. Appreciable leakage would alter the modeled powers and cross-covariance and could bias the retrieved moments. For a phased array, the required calibration would need to account for the polarization response at the selected scan direction; alternatively, that response would have to be included explicitly in an extended observation covariance.}

Let $M=2N$ be the number of transmitted pulses in a coherent record, with pulse interval $T_s$. The copolar sequences are $h_n=V_H[2n]$ and $w_n=V_V[2n+1]$, for $n=0,\ldots,N-1$. We stack them as
\begin{equation}\label{eq:stack}
\mathbf v=[h_0,\ldots,h_{N-1},w_0,\ldots,w_{N-1}]^T.
\end{equation}
The first $N$ entries contain the H returns at even pulse indices and the last $N$ contain the V returns at odd indices. Thus the time interval between consecutive samples of either sequence is $2T_s$, although the nearest H and V observations are separated by $T_s$. Keeping these two intervals distinct is essential: the delay between polarizations contributes both a Doppler phase shift and a loss of correlation.

Each received voltage contains scattered waves from many hydrometeors within the resolution volume. Their different distances produce different propagation phases, and the measured voltage is the sum of these elemental phasors. When many contributions with approximately uniformly distributed phases are present, the in-phase and quadrature components can be represented by zero-mean Gaussian variables. We accordingly model the voltage sequence as a zero-mean proper complex Gaussian process \cite{Bringi_Chandrasekar_2001,Doviak_Zrnic_1993}. Properness means that the additional covariance without complex conjugation is zero; the ordinary covariance matrix then completely specifies its distribution.

The echo is assumed wide-sense stationary over the coherent dwell: its mean is constant and the covariance depends on sample separation rather than absolute time. The usual ergodic assumption permits these ensemble correlations to be estimated from averages of the measured sequence. These are local assumptions for one dwell, not a requirement that precipitation remain uniform over an entire scan.

\redadd{A finite antenna beam receives echoes from a range of look directions, not from a single ray. Even spatially uniform wind can produce a spread of radial velocities across these directions, while wind shear and variations in particle motion can add further spread \cite{Doviak_Zrnic_1993}. The Doppler width fitted below represents the total spread within the antenna-weighted resolution volume; it is not a turbulence-only width. We assume that the effective H and V beam weighting is sufficiently similar to describe both returns by a common Doppler shape, and that this shape remains approximately constant during the short dwell. Angular variations within a beam several degrees wide are thus included only through the effective spectrum, not resolved or estimated separately. Strong shear, changing beam weighting during the dwell, or several distinct velocity populations can invalidate the single-Gaussian approximation. Pooling nearby range cells does not remove this beam broadening.}

\subsection{Doppler Correlation and the AHV Covariance Matrix}\label{subsec:covariance_model}
A covariance model requires a description of the distribution of radial velocities within the resolution volume. We assume one weather component with a Gaussian Doppler spectrum. Its center represents the mean radial motion, and its standard deviation represents Doppler width. The H and V powers may differ because the hydrometeors scatter the two polarizations differently, while their Doppler centers and widths are assumed equal because both returns describe the same population of moving particles. The Fourier relation between a Gaussian Doppler spectrum and its correlation gives the normalized correlation
\begin{equation}\label{eq:rho}
\rho[q]=\exp(-j2\pi q \mu_{fn})\exp[-2(\pi\sigma_{fn}q)^2].
\end{equation}
In \eqref{eq:rho}, the complex exponential describes the phase change caused by mean motion, whereas the real exponential describes the loss of correlation caused by the spread of velocities. Narrow spectra remain correlated over more lags; broad spectra decorrelate rapidly.

Here $q$ is a lag measured in transmitted-pulse intervals, $\mu_{fn}=2T_s v/\lambda$ is normalized mean Doppler velocity, and $\sigma_{fn}=2T_s\sigma_v/\lambda$ is normalized Doppler width. The wavelength is $\lambda$, while $v$ and $\sigma_v$ are in metres per second.

Let $S_h$ and $S_v$ denote the channel signal powers, $\rho_{HV}$ the lag-zero copolar correlation coefficient, and $\Phi_{DP}$ the differential phase in radians. The signal covariance sequences are
\begin{equation}\label{eq:covseq}
\begin{aligned}
R_{HH}[q]&=S_h\rho[q],\qquad R_{VV}[q]=S_v\rho[q],\\
R_{HV}[q]&=\sqrt{S_hS_v}\rho_{HV}e^{j\Phi_{DP}}\rho[q].
\end{aligned}
\end{equation}
The lag-zero coefficient $\rho_{HV}$ measures the magnitude of the H--V signal covariance relative to $\sqrt{S_hS_v}$, before the loss caused by the alternating observation times. The phase $\Phi_{DP}$ describes the phase difference between the copolar returns under the covariance convention in \eqref{eq:covseq}. Separating these quantities from $\rho[q]$ assumes that the distribution of particle size, shape, and orientation is separable from the distribution of radial velocity. Thus a decrease in the measured H--V correlation can arise from either a smaller intrinsic $\rho_{HV}$ or a broader Doppler spectrum. Their joint estimation must distinguish these two effects.

The receiver adds zero-mean white noise that is independent of the weather signal and independent between channels. Its known powers are $\nu_h$ and $\nu_v$. Noise contributes only to zero-lag autocovariance; it does not contribute to the expected H--V covariance. These powers are included in the model rather than subtracted from every measured covariance entry.

The finite covariance matrix, including noise, is
\begin{equation}\label{eq:covmatrix}
\mathbf C=
\begin{bmatrix}
S_h\mathbf T_0+\nu_h\mathbf I_N&
\sqrt{S_hS_v}\rho_{HV}e^{j\Phi_{DP}}\mathbf T_{-1}\\
\sqrt{S_hS_v}\rho_{HV}e^{-j\Phi_{DP}}\mathbf T_{-1}^H&
S_v\mathbf T_0+\nu_v\mathbf I_N
\end{bmatrix},
\end{equation}
where $[\mathbf T_\delta]_{a,b}=\rho[2(a-b)+\delta]$, $a,b=0,\ldots,N-1$. The entries follow directly from the observation times: $h_a$ and $h_b$ are separated by $2(a-b)T_s$, while $h_a$ and $w_b$ are separated by $[2(a-b)-1]T_s$. In particular,
\begin{equation}\label{eq:explicit_T0}
\mathbf T_0=
\begin{bmatrix}
\rho[0]&\rho[-2]&\cdots&\rho[-2N+2]\\
\rho[2]&\rho[0]&\cdots&\rho[-2N+4]\\
\vdots&\vdots&\ddots&\vdots\\
\rho[2N-2]&\rho[2N-4]&\cdots&\rho[0]
\end{bmatrix},
\end{equation}
and
\begin{equation}\label{eq:explicit_Tminus}
\mathbf T_{-1}=
\begin{bmatrix}
\rho[-1]&\rho[-3]&\cdots&\rho[-2N+1]\\
\rho[1]&\rho[-1]&\cdots&\rho[-2N+3]\\
\vdots&\vdots&\ddots&\vdots\\
\rho[2N-3]&\rho[2N-5]&\cdots&\rho[-1]
\end{bmatrix}.
\end{equation}
The same-polarization blocks therefore use even lags and the cross-polarization blocks use odd lags. Since $\rho[-q]=\rho[q]^*$, the reverse-channel block is the conjugate transpose of the H--V block and the complete covariance is Hermitian. In particular, the entries on the diagonal of $\mathbf T_{-1}$ are $\rho[-1]$, not $\rho[0]$: the two channels never provide simultaneous copolar samples in this record.

With the signal and noise contributions specified, the observation model is
\begin{equation}\label{eq:cgp}
\mathbf v\sim\mathcal{CN}(\mathbf0,\mathbf C(\boldsymbol\theta)).
\end{equation}
We fit $\boldsymbol\theta=[P_h,Z_{DR},\rho_{HV},\phi_{DP},\mu_{fn},\sigma_{fn}]^T$, where $P_h=10\log_{10}S_h$, $Z_{DR}=10\log_{10}(S_h/S_v)$, and $\phi_{DP}=180\Phi_{DP}/\pi$. A known range-dependent calibration converts $P_h$ to $Z_{HH}$; this additive offset in decibels does not change the simulated estimation errors.}

\blueadd{\subsection{Full-Covariance Likelihood}\label{subsec:likelihood}
The covariance model relates a candidate set of radar moments to the statistical distribution of the measured voltage vector. The likelihood measures how well that candidate explains the observed record. For the proper complex Gaussian model, the probability density is
\begin{equation}\label{eq:full_density}
p(\mathbf v;\boldsymbol\theta)=
\frac{\exp[-\mathbf v^H\mathbf C^{-1}(\boldsymbol\theta)\mathbf v]}
{\pi^M\det\mathbf C(\boldsymbol\theta)}.
\end{equation}
Taking the logarithm turns the product and exponential into a sum without changing the maximizing parameters. Up to the parameter-independent term $-M\log\pi$, the full CGP log-likelihood is
\begin{equation}\label{eq:full_ll}
\mathcal L_{\mathrm F}(\boldsymbol\theta;\mathbf v)
=-\log\det\mathbf C-\mathbf v^H\mathbf C^{-1}\mathbf v.
\end{equation}
The full-covariance MLE maximizes \eqref{eq:full_ll} over the six radar parameters. The quadratic term weights the measured voltages according to the predicted correlation and noise, while the determinant term accounts for the spread of the modeled distribution. Together they prevent an apparent fit obtained simply by increasing the modeled powers.

In numerical evaluation, a Cholesky factorization and triangular solves replace explicit matrix inversion. For a lower-triangular factor $\mathbf A$ satisfying $\mathbf C=\mathbf A\mathbf A^H$, the determinant term is $2\sum_m\log A_{mm}$ and the quadratic term is $\|\mathbf A^{-1}\mathbf v\|^2$. The solve does not form an inverse explicitly. Nevertheless, a new factorization is needed at each trial parameter vector, and the repeated calculation becomes expensive when many range--azimuth cells must be processed.

\subsection{Finite-Record Frequency-Domain Likelihood}\label{subsec:whittle}
A frequency-domain representation offers a less expensive approximation. The transformation itself does not lose information; the reduction in cost comes from neglecting correlations between different Doppler bins. To retain the alternating-polarization structure, the H and V sequences are transformed separately.

Let $\mathbf F_N$ be the unitary $N$-point DFT matrix, with entries $N^{-1/2}\exp(-j2\pi ka/N)$. The transformed data and covariance are
\begin{equation}\label{eq:transform}
\widetilde{\mathbf v}=\mathbf B\mathbf v,\quad
\mathbf B=\operatorname{diag}(\mathbf F_N,\mathbf F_N),\quad
\widetilde{\mathbf C}=\mathbf B\mathbf C\mathbf B^H.
\end{equation}
The linear transform preserves the proper complex Gaussian distribution. If the complete $\widetilde{\mathbf C}$ is retained, this is just a change of coordinates and gives the same likelihood as \eqref{eq:full_ll}.

To see what is approximated, define the transformed correlation block $\mathbf G_\delta=\mathbf F_N\mathbf T_\delta\mathbf F_N^H$. Its $(k,p)$ entry is
\begin{equation}\label{eq:transformed_block}
[\mathbf G_\delta]_{k,p}
=\frac{1}{N}\sum_{a=0}^{N-1}\sum_{b=0}^{N-1}
\rho[2(a-b)+\delta]e^{-j2\pi(ka-pb)/N}.
\end{equation}
For frequency-bin indices $k,p=0,\ldots,N-1$, setting the two frequency indices equal and collecting all pairs with the same lag $q=a-b$ gives
\begin{equation}\label{eq:bin_diagonal}
[\mathbf G_\delta]_{k,k}
=\sum_{q=-(N-1)}^{N-1}
\frac{N-|q|}{N}\rho[2q+\delta]e^{-j2\pi kq/N}.
\end{equation}
There are $N-|q|$ sample pairs at lag $q$. The resulting triangular weight is therefore a consequence of the finite observation time, not an additional data window.

The Whittle approximation replaces each $\mathbf G_\delta$ by its diagonal. After grouping the H and V coefficients at each frequency together, the transformed covariance becomes block diagonal with one $2\times2$ block per frequency. Thus covariance between different bins is neglected, while covariance between polarizations at the same bin is retained. Define $\mathbf y_k=[\widetilde v_k,\widetilde v_{N+k}]^T$. Its covariance is
\begin{equation}\label{eq:ck}
\mathbf C_k=
\begin{bmatrix}a_k&c_k\\c_k^*&b_k\end{bmatrix},
\end{equation}
where
\begin{equation}\label{eq:bin_terms}
\begin{aligned}
a_k&=S_h g_{0,k}+\nu_h,\quad b_k=S_v g_{0,k}+\nu_v,\\
c_k&=\sqrt{S_hS_v}\rho_{HV}e^{j\Phi_{DP}}g_{-1,k},\\
g_{\delta,k}
&=\sum_{q=-(N-1)}^{N-1}
\left(1-\frac{|q|}{N}\right)
\rho[2q+\delta]e^{-j2\pi kq/N}.
\end{aligned}
\end{equation}
The terms $a_k$ and $b_k$ are the expected H and V periodograms for the finite record, including receiver noise. The term $c_k$ is the expected cross-periodogram, including differential phase and the one-pulse time offset through $g_{-1,k}$. Consequently, this model fits the expected finite-record spectrum rather than samples of an infinite-duration Gaussian spectrum \cite{Dash_parametric_estimation,Whittle_debiased}. The distinction matters for short records, for which the finite observation time spreads spectral power across neighboring bins.

Each frequency pair is still a proper complex Gaussian vector. Treating the pairs as independent allows their two-channel densities to be multiplied, or their log-likelihoods to be added. Omitting parameter-independent constants gives the approximate log-likelihood
\begin{equation}\label{eq:whittle_ll}
\mathcal L_{\mathrm W}(\boldsymbol\theta;\mathbf v)
=-\sum_{k=0}^{N-1}
\left[\log\det\mathbf C_k+
\mathbf y_k^H\mathbf C_k^{-1}\mathbf y_k\right].
\end{equation}
For proper complex Gaussian data, uncorrelated frequency pairs would be independent, and the squared magnitude of each scalar coefficient has an exponential distribution. Finite records generally retain inter-bin correlation, so independence here is an approximation. The approximation is most natural when the correlation decays over lags short compared with the record length. Very narrow spectra retain long-lag correlation, making finite-record inter-bin dependence more important. The H--V coefficients within each pair remain correlated through $c_k$; replacing the pair by two independent scalar spectra would remove information about $\rho_{HV}$ and $\Phi_{DP}$.

Equation~\eqref{eq:bin_terms} can be evaluated with FFTs as shown in Appendix~\ref{Appendix_Likelihood_Computation}. The model calculation then requires $O(N\log N)$ operations and $O(N)$ storage, followed by $N$ small covariance evaluations. A dense full CGP factorization requires $O(M^3)$ operations and $O(M^2)$ storage. These orders describe one likelihood evaluation, not the complete optimization time.}

\blueadd{\subsection{Hybrid Estimation and Numerical Search}\label{subsec:optimization}
Once a trial parameter vector is specified, \eqref{eq:bin_terms} and \eqref{eq:whittle_ll} provide its likelihood. Estimation then consists of changing the parameters until a maximum is found. Because the parameters enter the powers, correlation magnitudes, and phases together, this is a coupled nonlinear problem rather than six independent moment calculations.

The six-parameter Whittle fit estimates all components of $\boldsymbol\theta$. The hybrid fit fixes $P_h$ and $\phi_{DP}$ at their PP estimates and maximizes the same likelihood over $Z_{DR}$, $\rho_{HV}$, $\mu_{fn}$, and $\sigma_{fn}$. It therefore retains the low-cost estimates of two variables and uses the likelihood for the remaining four. This choice follows the different behavior of the moments in Section~\ref{sec:Sim_results}: the complete Whittle fit does not consistently improve horizontal power and differential phase over PP, whereas selected remaining moments benefit from the modeled correlation. Fixing power and phase reduces the dimension of the numerical search from six to four. Their estimation errors still enter the fitted covariance, so the hybrid method does not treat these PP values as exact physical knowledge.

PP estimates also provide the initial point for the full and Whittle searches. This gives the numerical method an initial power level, phase, and Doppler location obtained directly from the observed record. The simulations use a derivative-free Nelder--Mead search: a set of trial parameter vectors is updated by comparing their objective values, without computing likelihood gradients. The negative log-likelihood is minimized, with penalties outside the prescribed parameter intervals. The intervals are $0\leq P_h\leq60$ dB, $-4\leq Z_{DR}\leq6$ dB, $0.60\leq\rho_{HV}\leq0.999$, $-180^\circ\leq\phi_{DP}\leq180^\circ$, $-0.49\leq \mu_{fn}\leq0.49$, and $0.005\leq\sigma_{fn}\leq0.25$. These are numerical search limits for the simulated cases, not detection thresholds. The single-record search allows 160 iterations and 500 objective evaluations; the joint search allows 180 and 600, respectively, with parameter and objective tolerances of $10^{-3}$. The comparisons therefore describe the implemented estimators under the same search procedure, rather than guaranteed global maxima.}

\redadd{Nelder--Mead provides a common numerical procedure for comparing the four- and six-parameter fits without requiring a separate gradient implementation for each likelihood. With a PP starting point and a modest number of fitted parameters, it also gives a direct way to evaluate the proposed covariance approximation using objective values alone. This is a practical choice for the present comparison, not a requirement of the Whittle formulation or evidence that derivative-free search is the most efficient option. Within the admissible interior, the correlation sums and covariance entries are differentiable with respect to the fitted parameters. Their derivatives could be used in a bounded gradient-based search, potentially reducing the number of likelihood evaluations. Such a comparison would need consistent parameter scaling, initialization, and stopping criteria; it is not part of the reported timing results.}

\blueadd{\subsection{Joint Estimation From Incoherent Records}\label{subsec:joint_records}
A longer coherent dwell is not the only way to obtain additional information. Let $\mathbf v_\ell$, $\ell=1,\ldots,L$, be short records with a common parameter vector but mutually incoherent echoes. In the independent-record simulations,
\begin{equation}\label{eq:joint_record_model}
\mathbf v_\ell\ \text{are independent},\qquad
\mathbf v_\ell\sim\mathcal{CN}(\mathbf0,\mathbf C(\boldsymbol\theta)).
\end{equation}
The records may have unrelated complex phases because no cross-record voltage products are required. What they share is the covariance determined by the common weather parameters. Under the independence assumption, their joint density is
\begin{equation}\label{eq:joint_density}
p(\mathbf v_1,\ldots,\mathbf v_L;\boldsymbol\theta)
=\prod_{\ell=1}^{L}p(\mathbf v_\ell;\boldsymbol\theta).
\end{equation}
Taking its logarithm therefore adds the individual log-likelihoods before fitting the common parameters:
\begin{equation}\label{eq:joint_full_mle}
\widehat{\boldsymbol\theta}_{\mathrm F,L}
=\arg\max_{\boldsymbol\theta}\sum_{\ell=1}^L
\mathcal L_{\mathrm F}(\boldsymbol\theta;\mathbf v_\ell),
\end{equation}
\begin{equation}\label{eq:joint_whittle_mle}
\widehat{\boldsymbol\theta}_{\mathrm W,L}
=\arg\max_{\boldsymbol\theta}\sum_{\ell=1}^L
\mathcal L_{\mathrm W}(\boldsymbol\theta;\mathbf v_\ell).
\end{equation}
With common noise powers, one model covariance is shared by the $L$ records. For the Whittle form, their frequency-bin products can also be accumulated before optimization:
\begin{equation}\label{eq:joint_summary}
\begin{aligned}
\mathbf Q_k&=\sum_{\ell=1}^L\mathbf y_{\ell,k}\mathbf y_{\ell,k}^H,\\
\mathcal L_{\mathrm W,L}
&=-\sum_k\left[L\log\det\mathbf C_k+
\operatorname{tr}(\mathbf C_k^{-1}\mathbf Q_k)\right].
\end{aligned}
\end{equation}
Each $\mathbf Q_k$ contains accumulated H and V spectral powers and the within-record H--V cross-products. It can be formed once from the observations, before the parameter search. The corresponding full-covariance form uses $\mathbf Q=\sum_\ell\mathbf v_\ell\mathbf v_\ell^H$ and evaluates $-L\log\det\mathbf C-\operatorname{tr}(\mathbf C^{-1}\mathbf Q)$. Thus increasing $L$ does not require a separate model factorization for every record. It adds observations of the same short-record covariance; it does not create the longer-lag information of a coherent record with $LM$ pulses.

Record-wise processing instead averages estimates obtained separately:
\begin{equation}\label{eq:recordwise_average}
\widehat{\boldsymbol\theta}_{\mathrm{avg}}
=\mathcal A\{\widehat{\boldsymbol\theta}_1,\ldots,
\widehat{\boldsymbol\theta}_L\}.
\end{equation}
For the simulation comparisons, $\mathcal A$ averages in the reported parameter units and uses circular averaging for differential phase. The joint hybrid estimator fixes power and phase at these PP averages. Joint fitting and record-wise averaging use the same input records, but only joint fitting imposes a common parameter vector while evaluating the likelihood. Averaging separately obtained estimates can reduce their random fluctuations, yet a finite-record bias can remain. The joint approach combines the information in the observations before the nonlinear fit and can therefore behave differently even when the total number of received samples is identical.

Nearby radar cells can supply such records when their weather parameters vary slowly in space. This assumption does not itself ensure statistical independence. The measured-data application therefore distinguishes the ideal independent records used in simulation from adjacent range bins that are correlated by range processing.}

\blueadd{\subsection{Simulation Methodology and Theoretical Variance}\label{subsec:simulation_method}
The simulations evaluate how accurately each estimator retrieves a known set of radar moments under the assumed signal model. For each selected parameter vector, the AHV covariance in \eqref{eq:covmatrix} is first formed using the actual alternating sample times. A Cholesky factorization then gives $\mathbf C=\mathbf A\mathbf A^H$. Independent real standard-normal vectors $\mathbf x$ and $\mathbf z$ generate a unit-variance proper complex Gaussian vector and the simulated record:
\begin{equation}\label{eq:simulation_draw}
\mathbf u=\frac{\mathbf x+j\mathbf z}{\sqrt2},
\qquad \mathbf v=\mathbf A\mathbf u.
\end{equation}
This construction gives $\mathbb E[\mathbf v]=\mathbf0$ and
\begin{equation}\label{eq:simulation_cov}
\mathbb E[\mathbf v\mathbf v^H]
=\mathbf A\mathbb E[\mathbf u\mathbf u^H]\mathbf A^H
=\mathbf C.
\end{equation}
It therefore generates the prescribed powers, polarimetric correlation, differential phase, and Doppler correlation together \cite{heylen_assessing_data_quality,Ivic_radar_sim}. Receiver noise is already included in $\mathbf C$, so no second noise sequence is added. The numerical factorization adds a diagonal regularization of $10^{-10}\operatorname{tr}(\mathbf C)/M$ for stability.

A new pair of Gaussian vectors produces each independent Monte Carlo realization. All estimators process the same voltage realization, so differences between their errors arise from the processing method rather than different simulated echoes. For the incoherent-record experiment, $L$ independent draws are generated at the same parameter vector and supplied to every competing method. Section~\ref{sec:Sim_results} specifies the width grid, record counts, and realization counts.

Let $K$ denote the number of Monte Carlo realizations and let $e_i^{(r)}=\widehat\theta_i^{(r)}-\theta_i$ denote the error of parameter $i$ in realization $r$. Differential-phase errors are reduced to the principal interval $[-180^\circ,180^\circ)$ before calculating the statistics. The empirical bias and root-mean-square error (RMSE) are
\begin{equation}\label{eq:mc_errors}
\overline e_i=\frac1K\sum_{r=1}^{K}e_i^{(r)},
\qquad
\operatorname{RMSE}_i=
\sqrt{\frac1K\sum_{r=1}^{K}(e_i^{(r)})^2}.
\end{equation}
Standard deviation describes the spread about the empirical mean rather than about the true parameter. Comparing it with RMSE helps distinguish random variability from bias, which is important for short records and for estimates affected by parameter limits. Errors are evaluated in the fitted parameter units: decibels for power and differential reflectivity, degrees for differential phase, and normalized units for $\mu_{fn}$ and $\sigma_{fn}$.

The PP formulas in Appendix~\ref{Appendix_PP} provide the conventional low-cost reference. The full CGP fit tests the benefit of using the complete modeled covariance, the Whittle fit tests the frequency-domain approximation, and the hybrid fit tests the reduction from six fitted parameters to four. This Monte Carlo comparison evaluates accuracy when the assumed weather spectrum is correct. The measured-data application in Section~\ref{sec:measurements} examines the spatial behavior of the estimators when the spectrum and local homogeneity need not follow that idealization exactly.

Fisher information describes how distinguishable nearby parameter values are under the signal model. Its inverse supplies a local theoretical-variance reference. Following the inverse-sensitivity interpretation of Levin \cite[eq.~(4)]{Levin1965}, Appendix~\ref{Appendix_FIM} states the relation to estimator bias. Both the RMSE and standard-deviation plots show $\sqrt{[\mathbf J^{-1}]_{ii}}$ in black for the full finite-record CGP model, so the reference has the same units as the plotted errors. For $L$ independent records with the same covariance, information adds and the reference decreases by $1/\sqrt L$. This quantity is not the actual variance of each implemented estimator, nor a universal lower bound on the RMSE of biased estimators. The Monte Carlo errors provide the direct accuracy comparison.}

\section{Simulation Results}\label{sec:Sim_results}
\blueadd{\subsection{Single Coherent Record}
The first comparison examines how the estimators respond as the Doppler spectrum broadens while the coherent dwell remains fixed. Increasing width reduces correlation between pulses and makes the AHV temporal-decorrelation correction more demanding. This separates a narrow-spectrum case, in which several sample lags remain informative, from a broad-spectrum case, in which only the shortest lags retain substantial correlation. The comparison uses $M=64$ transmitted pulses and varies normalized Doppler width over 40 equally spaced values from 0.02 to 0.14. Table~\ref{tab:Sim_setup} lists the remaining parameters. At each width, 500 independent realizations are processed by PP, the full CGP MLE, the six-parameter Whittle MLE, and the hybrid Whittle MLE. The signal-to-noise ratio (SNR) refers to horizontal signal power divided by horizontal noise power; the two channel noise powers are equal.}

\begin{table}[t]
\centering
\caption{\blueadd{Parameters for the single-record simulations.}}
\label{tab:Sim_setup}
\blueadd{\begin{tabular}{lc}
\toprule
Parameter & Value\\
\midrule
Transmitted pulses, $M$ & 64\\
Realizations per width & 500\\
Normalized mean velocity, $\mu_{fn}$ & 0.30\\
Normalized Doppler width, $\sigma_{fn}$ & 0.02--0.14 (40 points)\\
Horizontal SNR & 25 and 5 dB\\
Differential phase, $\phi_{DP}$ & $20^\circ$\\
Copolar correlation, $\rho_{HV}$ & 0.98\\
Horizontal power, $P_h$ & 28 dB\\
Differential reflectivity, $Z_{DR}$ & 1 dB\\
\bottomrule
\end{tabular}}
\end{table}

\begin{figure*}[!t]
\centering
\includegraphics[width=0.85\textwidth]{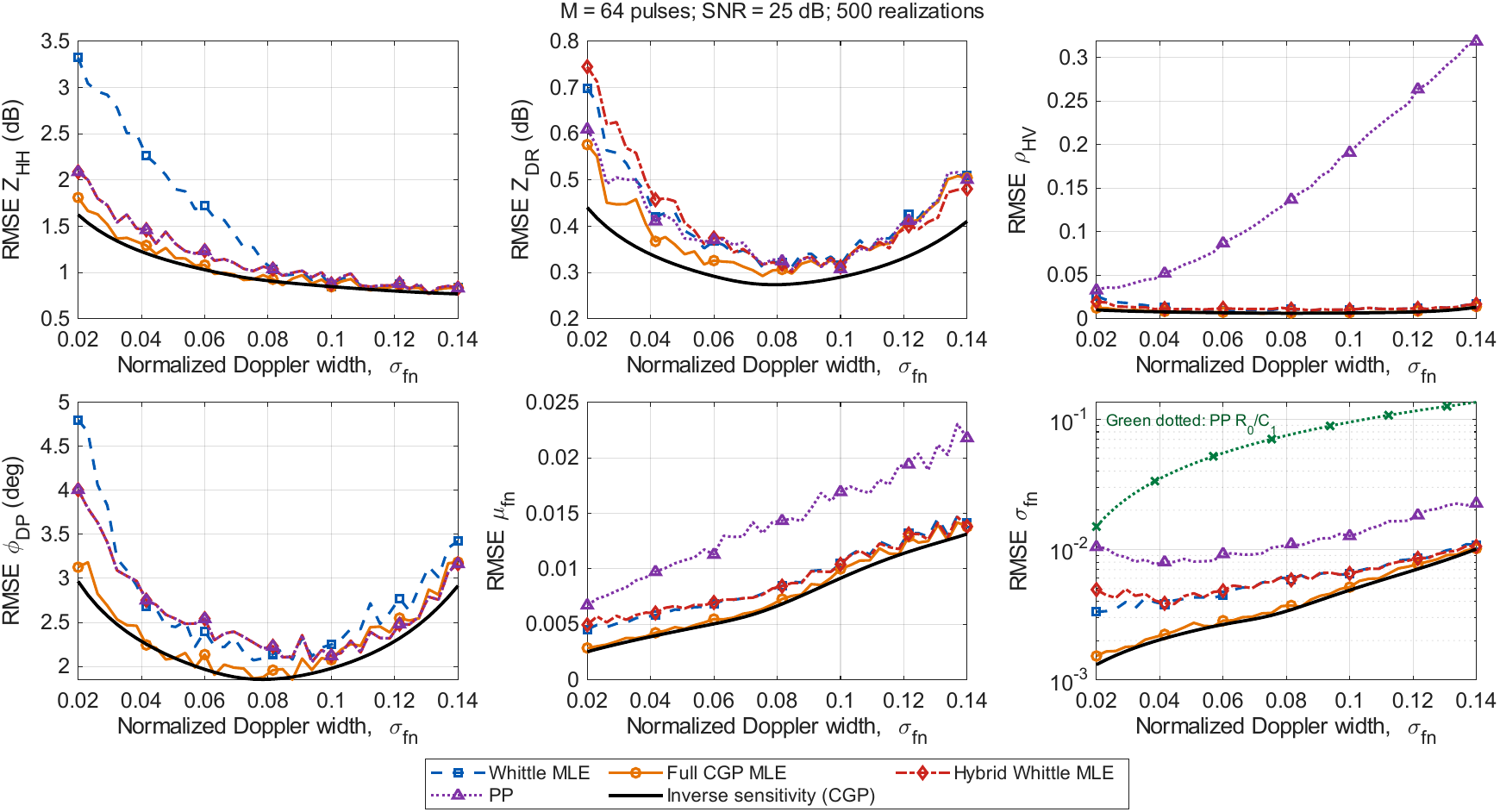}
\caption{\blueadd{RMSE versus normalized Doppler width for $M=64$ and 25 dB SNR, using 500 realizations at each of 40 widths. The full CGP, Whittle, hybrid Whittle, and PP estimators use the same realizations. Hybrid power and differential-phase curves coincide with PP. The green dotted width curve is the PP $R_0/C_1$ variant. Black curves show $\sqrt{[\mathbf J^{-1}]_{ii}}$, with the inverse-sensitivity interpretation of Levin \cite[eq.~(4)]{Levin1965}. Width-error ordinates are logarithmic in all theoretical plots; estimator colors and line styles are retained throughout.}}
\label{fig:rmse_high_SNR}
\end{figure*}

\blueadd{Figure~\ref{fig:rmse_high_SNR} compares the errors at 25 dB SNR. The likelihood fits give their clearest advantage over PP as the Doppler spectrum broadens. At $\sigma_{fn}=0.14$, the hybrid width RMSE is 0.0106, compared with 0.0227 for PP, and the normalized velocity RMSE decreases from 0.0218 to 0.0138. The hybrid and full CGP width errors are close at this point; the full CGP value is 0.0102. The improvement in copolar correlation is also large because the AHV temporal-decorrelation correction becomes sensitive to noisy lag estimates at broad widths. The likelihood instead fits the common Doppler shape and copolar correlation together.}

\blueadd{Horizontal power and differential phase behave differently. Fitting them with the six-parameter Whittle form does not give a consistent advantage over PP. The hybrid estimator retains their PP values, so those curves coincide by construction. For the other moments, the four-parameter fit remains close to the six-parameter Whittle fit in much of the tested range. This supports reducing the search dimension without requiring every radar moment to be estimated numerically.}

\begin{figure*}[!t]
\centering
\includegraphics[width=0.85\textwidth]{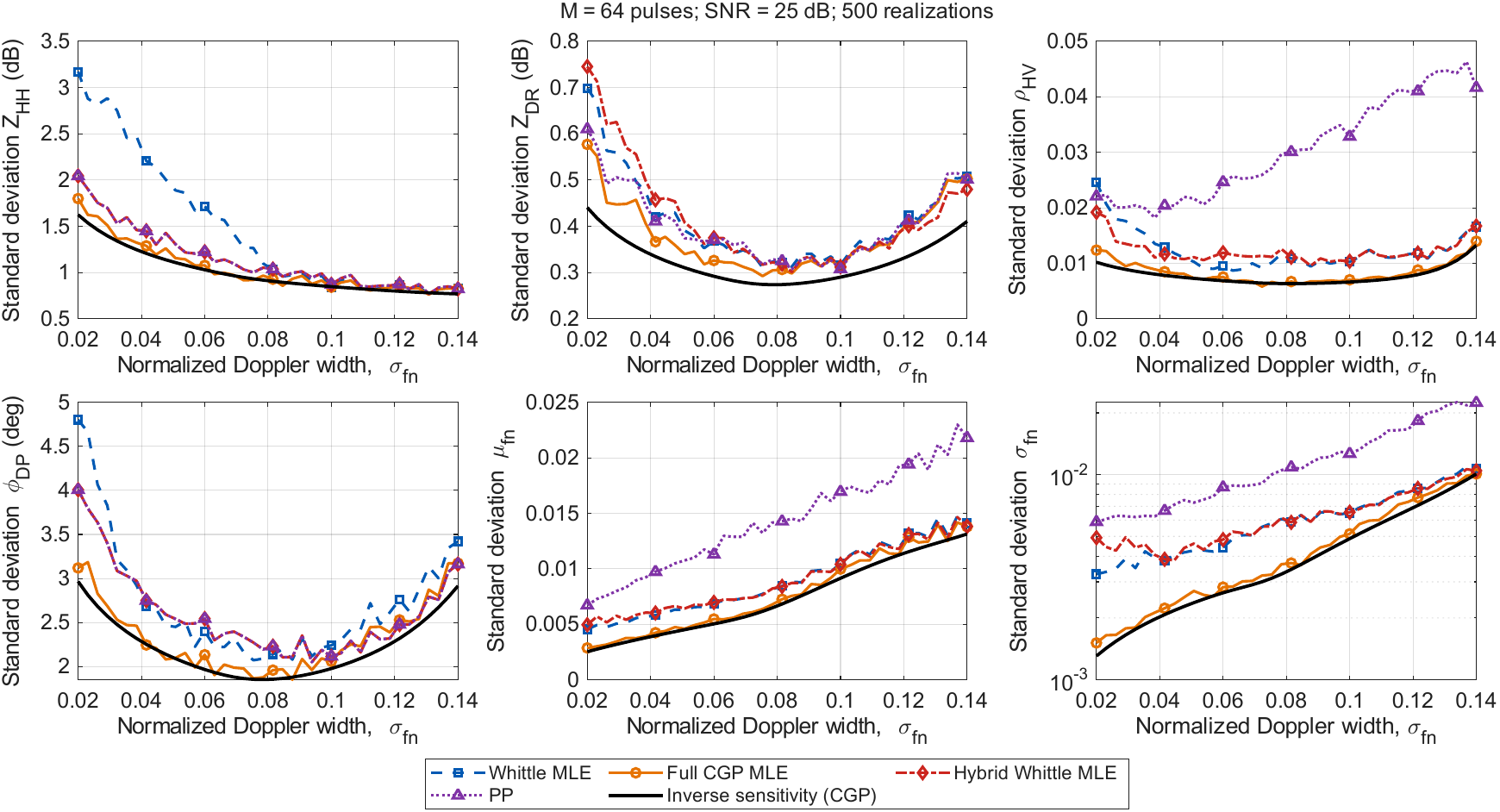}
\caption{\blueadd{Standard deviation for the 25 dB SNR experiment. Black curves show $\sqrt{[\mathbf J^{-1}]_{ii}}$ for the full finite-record CGP model, with the inverse-sensitivity interpretation of Levin \cite[eq.~(4)]{Levin1965}. The theoretical variance is $[\mathbf J^{-1}]_{ii}$; its square root is shown to match the ordinate units.}}
\label{fig:std_high_SNR}
\end{figure*}

\blueadd{Figure~\ref{fig:std_high_SNR} separates random variability from the RMSE comparison. In both the RMSE and standard-deviation plots, black curves show the square root of the full-CGP theoretical variance, interpreted through inverse sensitivity as in \cite[eq.~(4)]{Levin1965}. For a locally unbiased estimator, this is a reference for attainable error under the assumed model; it is not a universal lower bound on the RMSE of the finite-record, biased estimators considered here. The large separation between PP and the likelihood-based copolar-correlation and width curves at broad widths is consistent with Fig.~\ref{fig:rmse_high_SNR}. Curves below the reference do not imply a violation of a variance bound: the estimators are biased at finite record lengths and include numerical parameter limits.}

\begin{figure*}[!t]
\centering
\includegraphics[width=0.85\textwidth]{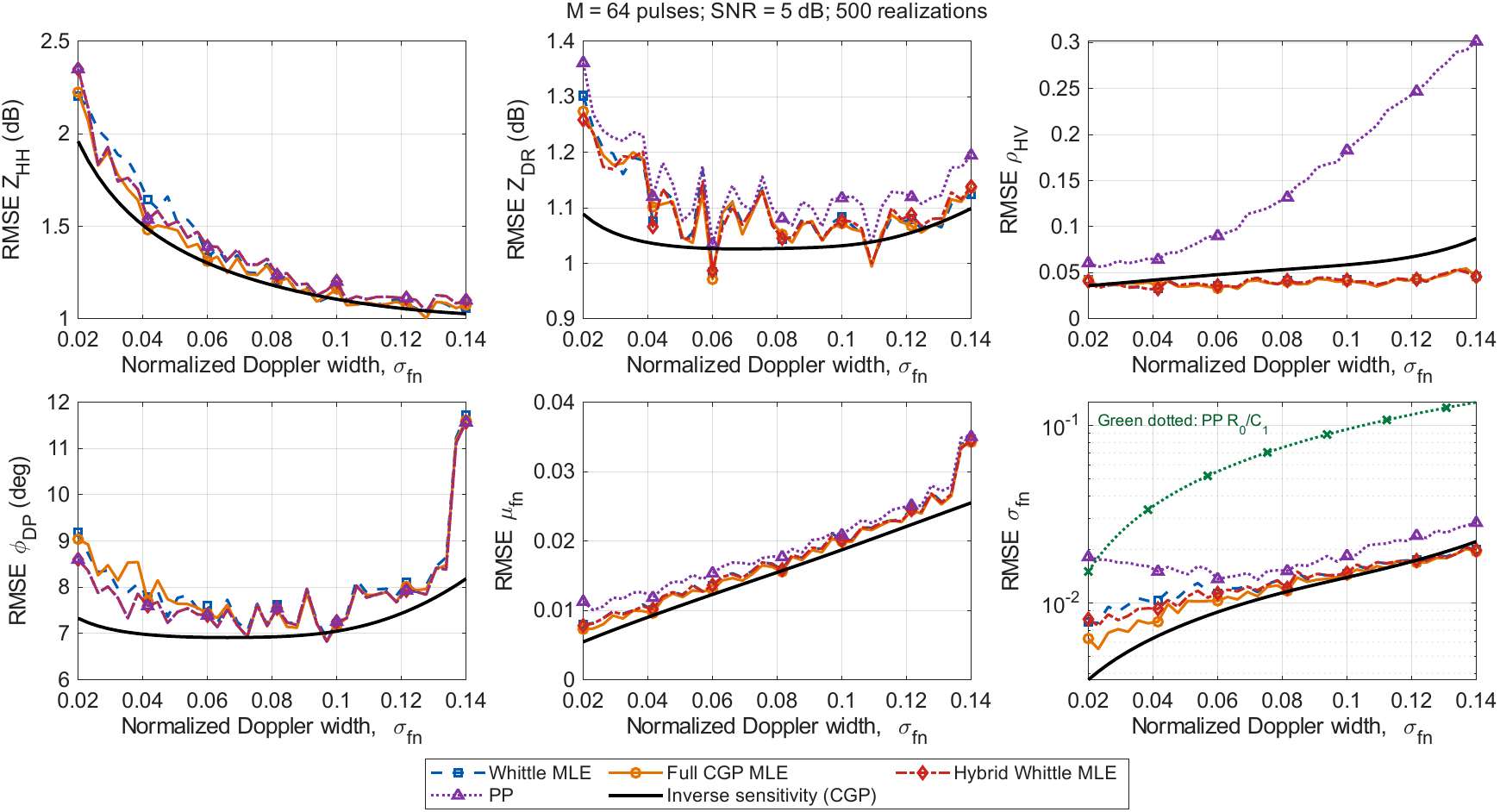}
\caption{\blueadd{RMSE for $M=64$ and 5 dB SNR with the same width grid and realization count as Fig.~\ref{fig:rmse_high_SNR}. Black curves show the full-CGP inverse-sensitivity reference $\sqrt{[\mathbf J^{-1}]_{ii}}$. The additional green dotted curve in the width panel is the PP $R_0/C_1$ variant defined in Appendix~\ref{Appendix_PP}.}}
\label{fig:rmse_low_SNR}
\end{figure*}

\blueadd{At 5 dB SNR, Fig.~\ref{fig:rmse_low_SNR} shows larger errors and a less uniform gain. At $\sigma_{fn}=0.14$, the hybrid width RMSE is 0.0198 compared with 0.0283 for PP, while the velocity errors are nearly the same (0.0345 and 0.0350). The differential-reflectivity improvement is also modest at this point. Receiver noise weakens the sample correlations, so using the model does not recover the same precision as in the high-SNR case. The results favor selecting the processing method according to the required moment and echo conditions rather than expecting one estimator to dominate everywhere.}

\blueadd{\subsection{Short Records With Incoherent Averaging}\label{subsec:sim_joint_records}
The width-sweep results show the benefit and limitations of a model-based fit for one coherent record. A separate question is whether additional short records are better used by averaging their moment estimates or by fitting their common weather parameters directly. To examine this, the next experiment fixes $M=16$ and $\sigma_{fn}=0.08$ and increases the number of independent records through $L=1,2,4,8,16,32$. Each point uses 100 Monte Carlo realizations; all records share the parameters in Table~\ref{tab:Sim_setup}. PP, Whittle, and full CGP estimates are first obtained record by record and averaged. These three baselines are compared with joint Whittle, joint full CGP, and hybrid joint Whittle estimation. Thus every method receives the same number of samples, while the way they are combined differs.}

\begin{figure*}[!t]
\centering
\includegraphics[width=0.85\textwidth]{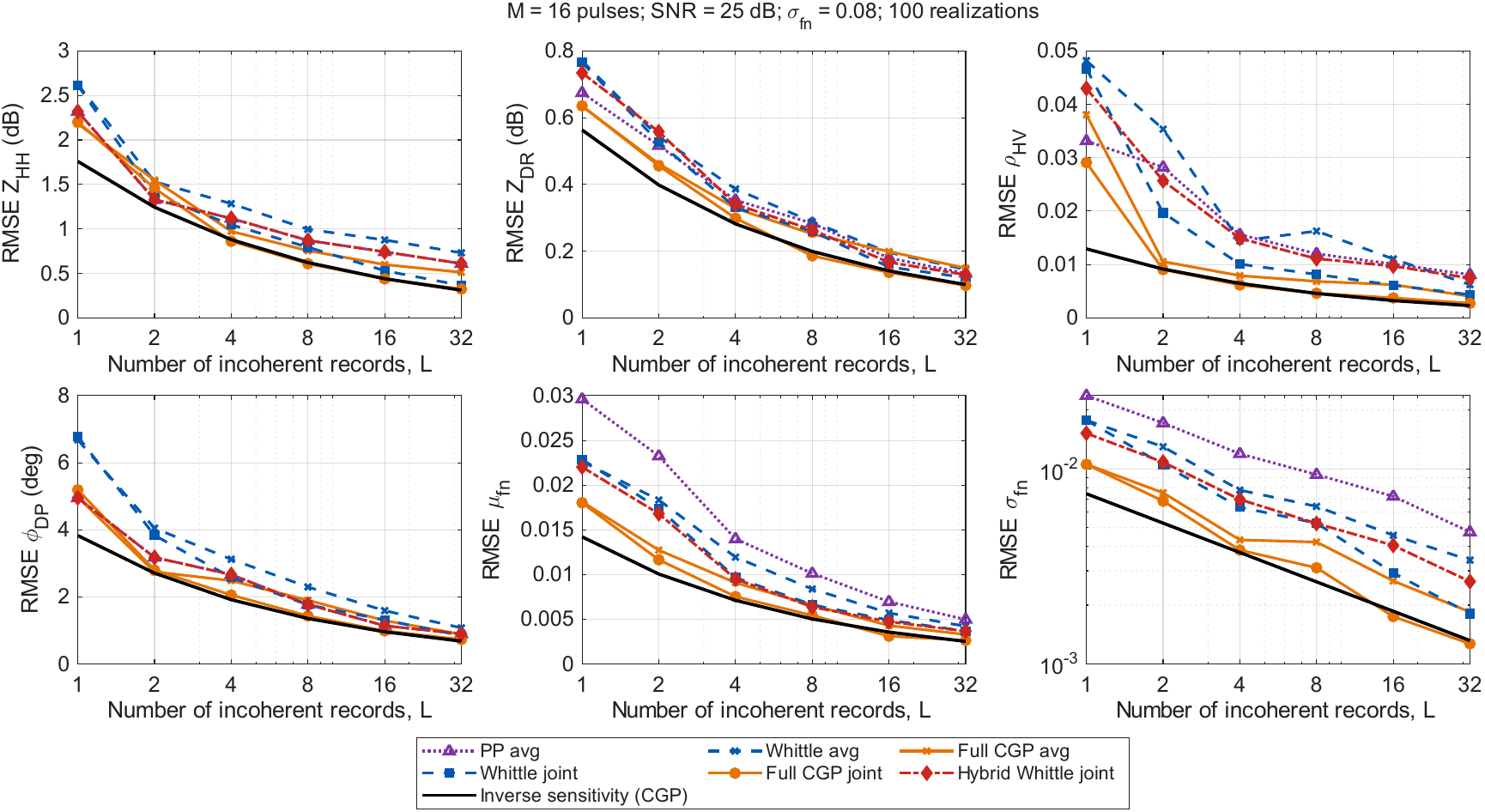}
\caption{\blueadd{RMSE versus independent-record count at $M=16$, $\sigma_{fn}=0.08$, and 25 dB SNR, with 100 realizations per point. Record-wise methods average separately obtained estimates; joint methods fit one common parameter vector. Colors and line styles identify the estimator family consistently with the width-sweep plots; filled markers identify joint fits. Black curves show $\sqrt{[\mathbf J_1^{-1}]_{ii}/L}$, where $\mathbf J_1$ is the information matrix for one record.}}
\label{fig:joint_records_high_snr}
\end{figure*}

\blueadd{At 25 dB SNR, Fig.~\ref{fig:joint_records_high_snr} shows that fitting the common parameters is more effective than averaging separately fitted records for several moments. At $L=32$, joint Whittle processing reduces the RMSE relative to record-wise Whittle averaging by approximately 50\% for horizontal power, 17\% for differential reflectivity, 30\% for copolar correlation, 21\% for differential phase, 13\% for velocity, and 47\% for width. The joint full CGP estimator gives the smallest error for all six parameters at this point. Relative to PP averaging, the hybrid joint estimator reduces velocity and width RMSE by approximately 26\% and 44\%. Its changes in differential reflectivity and copolar correlation are smaller.}

\begin{figure*}[!t]
\centering
\includegraphics[width=0.85\textwidth]{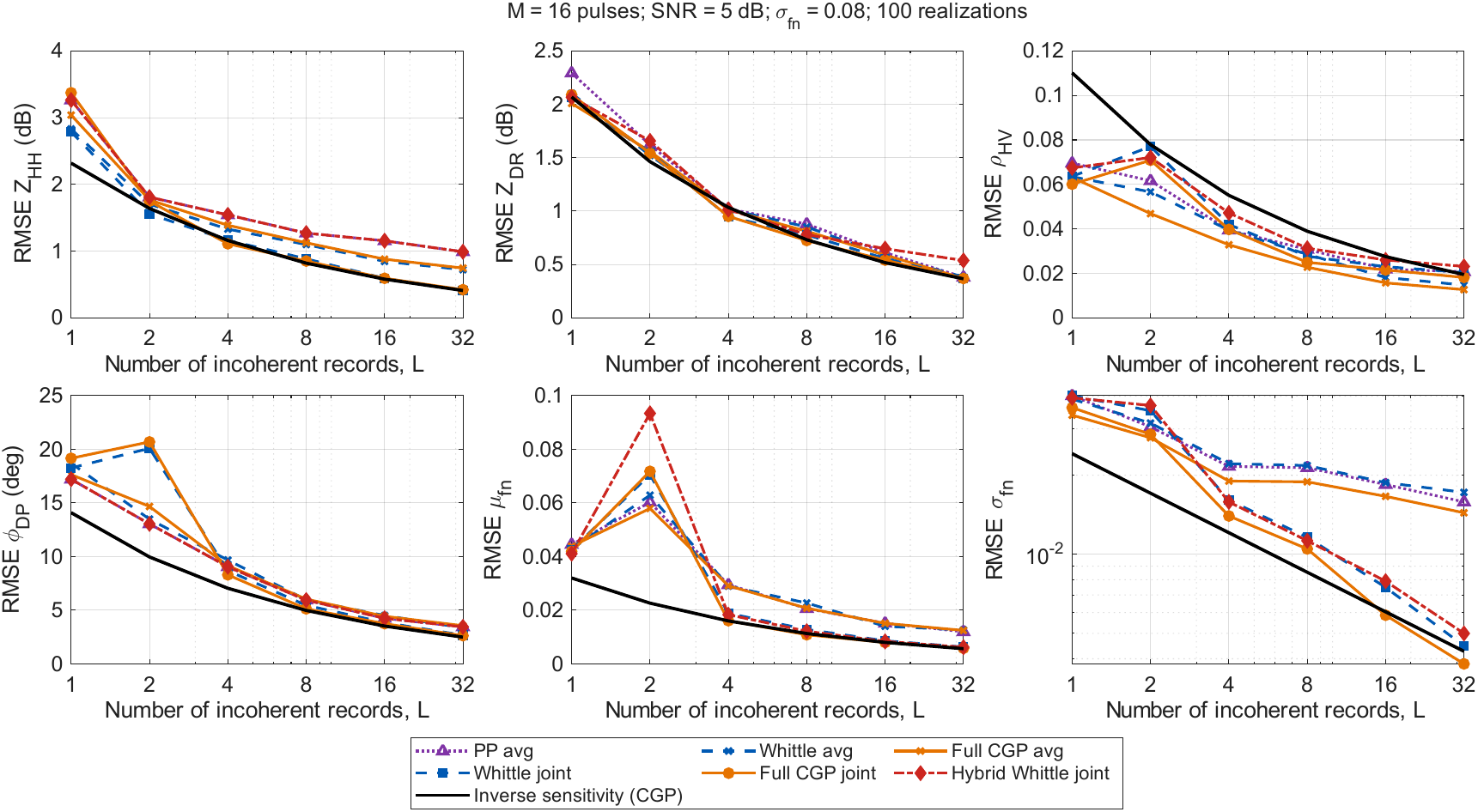}
\caption{\blueadd{Independent-record comparison at 5 dB SNR, with $M=16$, $\sigma_{fn}=0.08$, and 100 realizations per point. Black curves show the full-CGP inverse-sensitivity reference $\sqrt{[\mathbf J_1^{-1}]_{ii}/L}$. Joint processing gives its clearest gains in velocity and width. The polarimetric gain remains sensitive to SNR and to the parameters fixed by the hybrid estimator.}}
\label{fig:joint_records_low_snr}
\end{figure*}

\blueadd{The low-SNR comparison in Fig.~\ref{fig:joint_records_low_snr} makes the moment dependence especially clear. At $L=32$, the hybrid joint estimator reduces the velocity and width RMSE by approximately 48\% and 68\% relative to PP averaging, but increases the differential-reflectivity and copolar-correlation errors. Joint fitting reduces fluctuations in the common Doppler shape, whereas fixing a noisy PP power estimate can limit the polarimetric fit. The six-parameter joint Whittle fit reduces the width RMSE by approximately 74\% relative to record-wise Whittle averaging. The full CGP fit gives smaller errors than joint Whittle for four variables at this point; their power and differential-reflectivity errors are comparable. These results do not establish a general accuracy advantage of Whittle over the full model.}

\blueadd{\subsection{Computation Time}\label{subsec:timing}
The accuracy comparison uses the same likelihoods as the signal model, while their evaluation cost depends on the implementation. Table~\ref{tab:timing} measures one candidate-parameter evaluation in MATLAB R2025b on an Intel Core i5-13500 processor. The full CGP calculation forms a vectorized covariance matrix, factorizes it once, and reuses the factor for all $L$ records. The FFT Whittle calculation forms the two finite-record lag transforms and evaluates \eqref{eq:joint_summary}. Data transforms and record-product accumulation are performed before timing because they do not depend on the candidate parameters. Both evaluations use 25 dB SNR and $\sigma_{fn}=0.08$. After 30 warm-up evaluations, the median of nine batches of 300 evaluations is reported. The FFT result is checked against the dense transformed-covariance expression before timing.}

\begin{table}[t]
\centering
\caption{\blueadd{Time per likelihood evaluation in microseconds. The ratio is full CGP time divided by FFT Whittle time.}}
\label{tab:timing}
\blueadd{\begin{tabular}{rrrrr}
\toprule
$M$ & $L$ & Full CGP & Whittle & Ratio\\
\midrule
16 & 1 & 20.4 & 6.8 & 3.0 \\
16 & 5 & 39.7 & 11.9 & 3.3 \\
16 & 32 & 42.5 & 8.8 & 4.8 \\
64 & 1 & 173.3 & 21.7 & 8.0 \\
64 & 5 & 135.6 & 21.8 & 6.2 \\
64 & 32 & 214.9 & 17.7 & 12.2 \\
128 & 1 & 1009.2 & 36.8 & 27.4 \\
128 & 5 & 1014.9 & 16.0 & 63.6 \\
128 & 32 & 1135.3 & 37.5 & 30.3 \\
\bottomrule
\end{tabular}
}
\end{table}

\blueadd{The timing comparison isolates the covariance calculation from the numerical search. A full estimator also requires initialization and repeated candidate evaluations, and the number of evaluations can differ between likelihoods and between four- and six-parameter fits. Thus these timings support the lower cost of the Whittle objective but are not an end-to-end radar-throughput benchmark. PP remains a closed-form calculation; conventional DFT moment processing adds a transform and spectral sums without a parameter search. The hybrid method lies between these low-cost processors and full CGP estimation by using a cheaper likelihood and fitting fewer moments.}

\blueadd{The independent-record experiment describes a locally uniform weather volume with independent echoes. Real range records can be correlated by the radar processing, and weather parameters can change across an averaging window. The measured-data comparison therefore uses identical neighborhoods for PP averaging and the hybrid fit and examines the resulting spatial fields directly.}

\section{Measurement Results} \label{sec:measurements}
\subsection{Setup}
\redadd{MESEWI is mechanically scanned, so these measurements assess the AHV moment estimator without testing an electronically steered polarization response. The copolar-input assumption in Section~\ref{subsec:signal_model} is retained; the processing below is not a measurement or correction of cross-polar leakage. The finite beamwidth also contributes to the observed Doppler spread. Consequently, the reported widths describe the antenna-weighted weather echo and are not corrected for angular broadening.}

\blueadd{The MESEWI X-band radar at TU Delft provides the measured precipitation data. The scan beginning at 08:18:18 UTC on 22 August 2025 contains 115 azimuth records at approximately $2.016^\circ$ elevation. The Level-I header gives a bandwidth of 3.5 MHz and a range-bin spacing of 42.83 m. The processor uses 64 co-polar samples per channel, corresponding to $M=128$ alternating transmitted sweeps. The fast-time data are range-windowed and Fourier transformed before Doppler processing. Subtracting each channel's slow-time mean removes its stationary component; the likelihood therefore omits the zero-Doppler Fourier coefficient. A common horizontal reflectivity scale is applied to both channels, preserving the signal-power ratio used for $Z_{DR}$, while the likelihood retains the range-dependent H- and V-channel noise powers.}

\begin{table}[t] 
\centering
\caption{MESEWI Measurement Parameters}
\renewcommand{\arraystretch}{1.2}
\begin{tabular}{l c}
\hline
\textbf{Parameter} & \textbf{Value} \\
\hline
Latitude Location & $51.9992^\circ$ \\
Longitude Location & $4.3735^\circ$ \\
Center Frequency & 9.29 GHz \\
Sampling Frequency & 10 MHz \\
Bandwidth & \blueadd{3.5 MHz} \\
Antenna Elevation Angle & \blueadd{$2.016^\circ$} \\
\blueadd{Rotation speed} & \blueadd{1 revolution/min} \\
\blueadd{Transmit antenna half-power beamwidth} & $2.1^\circ$ \\ 
\blueadd{Receive antenna half-power beamwidth} & $2.1^\circ$ \\
\blueadd{Sweep time} & \blueadd{508 $\mu$s} \\
\hline
\end{tabular} \label{tab:Meas_setup}
\end{table}

\blueadd{Measured Doppler velocity and width are expressed in m\,s$^{-1}$. With the transmitted-sweep interval $T_s=508\,\mu$s and wavelength $\lambda=c/f_c$ at $f_c=9.29$ GHz, the conversions are $v=\lambda \mu_{fn}/(2T_s)$ and $\sigma_v=\lambda\sigma_{fn}/(2T_s)$. Here $c$ is the speed of light; the common conversion factor is approximately $31.76$ m\,s$^{-1}$. The interval between successive samples of the same polarization is $2T_s$, as already accounted for in the model's covariance lags.}

\begin{figure*}[!t]
  \centering
  \includegraphics[width=0.87\textwidth]{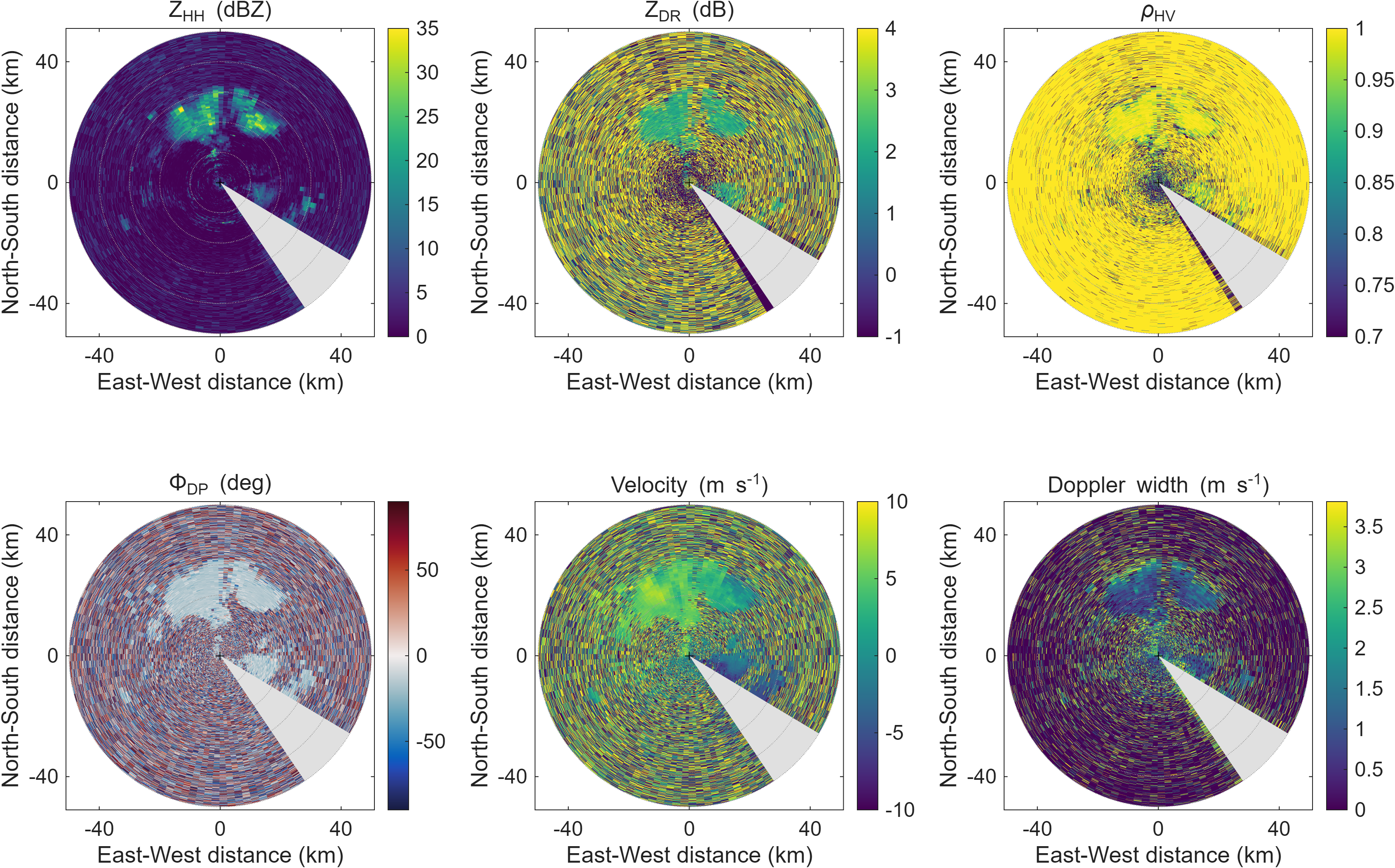}
  \caption{\blueadd{Single-cell pulse-pair fields for the 22 August 2025 MESEWI scan. The six panels cover the 0--50 km analysis grid, with the common PARSAX-affected sector excluded in light gray. North is at the top and east is to the right. Range rings are spaced by 10 km. Reflectivity, differential reflectivity, copolar correlation, velocity, and Doppler width share the Viridis palette; differential phase uses a blue--off-white--red palette with neutral color at zero. Each variable retains identical color limits and mapping in the moving-estimator comparisons.}}
  \label{fig:PP_all_measdata}
\end{figure*}

\blueadd{Figure~\ref{fig:PP_all_measdata} presents the single-cell pulse-pair fields as plan position indicator (PPI) plots. Every cell in the 0--50 km analysis grid is processed, including the first kilometre and noise-dominated cells. The Polarimetric Agile Radar in S- and X-band (PARSAX) is TU Delft's S-band polarimetric Doppler research radar, installed on the roof of the EWI building. A common angular exclusion filter removes eight contaminated rays associated with obstruction of the field of view by the PARSAX installation. Their recorded azimuths lie between $122.52^\circ$ and $144.37^\circ$, measured clockwise from north. The filter is applied after estimation to all three processors over the full displayed range; the excluded sector is shown in light gray without interpolation. It removes 9\,336 cells from the comparisons, leaving 124\,869 displayed cells. Since the moving neighborhoods contain only range cells at the same azimuth, no retained estimate uses an excluded ray. North is at the top of each PPI and east is to the right. Quality indicators are stored separately: they identify cells with at least 3 dB signal-to-noise ratio in both channels, range beyond 1 km, converged fits, and no numerical power-floor use in the neighborhood. These indicators do not determine whether a cell is computed or whether it enters a moving window. They do not constitute a precipitation classification.}

\blueadd{\subsection{Moving Range-Window Estimation}
For a center cell with range index $r$, the nominal neighborhood is $\{r-2,\ldots,r+2\}$ at the same azimuth. The window advances by one range bin, producing an estimate at every grid cell. It includes neighboring cells regardless of their signal-to-noise ratio and contracts only at the first and last range bins of the analysis grid. Let $\mathcal N_r$ denote this retained neighborhood and let $L_r=|\mathcal N_r|\leq5$ denote its number of records. The local estimate maximizes
\begin{equation}
 \widehat{\boldsymbol\theta}_r
 =\underset{\boldsymbol\theta}{\operatorname{arg\,max}}\,
 \sum_{\ell\in\mathcal N_r}
 \mathcal L_{\mathrm W}(\boldsymbol\theta;\mathbf v_\ell),
 \label{eq:moving_range}
\end{equation}
where $\mathbf v_\ell$ stacks the H and V samples from range cell $\ell$ and $\mathcal L_{\mathrm W}$ is the frequency-bin likelihood defined in the methodology. The hybrid form fixes horizontal reflectivity and differential phase at their moving pulse-pair estimates and fits the remaining four moments. The power average is formed in linear units, differential reflectivity and spectrum width are averaged over the record estimates, and circular averages are used for phase and normalized velocity. The comparison includes single-cell pulse-pair processing, pulse-pair averaging over the same neighborhood, and the moving hybrid likelihood.}

\blueadd{Noise-subtracted pulse-pair powers can be nonpositive in weak echoes. To provide a finite initializer at every cell, the processor floors each channel's signal power at $10^{-4}$ times its noise power when forming the pulse-pair products. The moving horizontal signal-power average is floored at the same fraction of the mean noise power before being fixed in the hybrid likelihood. Every neighborhood requiring this numerical floor is flagged. Such estimates depend on the imposed floor and do not establish a detected weather signal.}

\blueadd{The measured-data search uses the wider intervals $-8\leq Z_{DR}\leq10$ dB, $0.01\leq\rho_{HV}\leq0.9999$, $-0.499\leq \mu_{fn}\leq0.499$, and $0.002\leq\sigma_{fn}\leq0.25$ to include weak and nonprecipitation echoes. The Nelder--Mead tolerances are $10^{-4}$; an initial limit of 180 iterations and 450 evaluations is increased to 600/1500 and then 2000/5000 for unconverged fits. These limits describe numerical processing, not echo classification.}

\blueadd{The five-bin window has a nominal range extent of approximately 214 m while successive estimates remain spaced by 42.83 m. Adjacent output estimates share samples and are consequently correlated. The range window also correlates the input range records: the normalized Fourier transform of its squared amplitude gives an adjacent-bin noise-correlation magnitude of approximately 0.82 before mirror combination. Accordingly, the sum in \eqref{eq:moving_range} is used as a local likelihood approximation for these measured records. The independent-record variance scaling from simulation cannot be assigned directly to $L_r$ adjacent measured bins. Sharp range gradients can also violate the locally common weather-parameter assumption and can be broadened by the moving window.}

\subsection{Results}
\begin{figure*}[!t]
  \centering
  \includegraphics[width=0.96\textwidth]{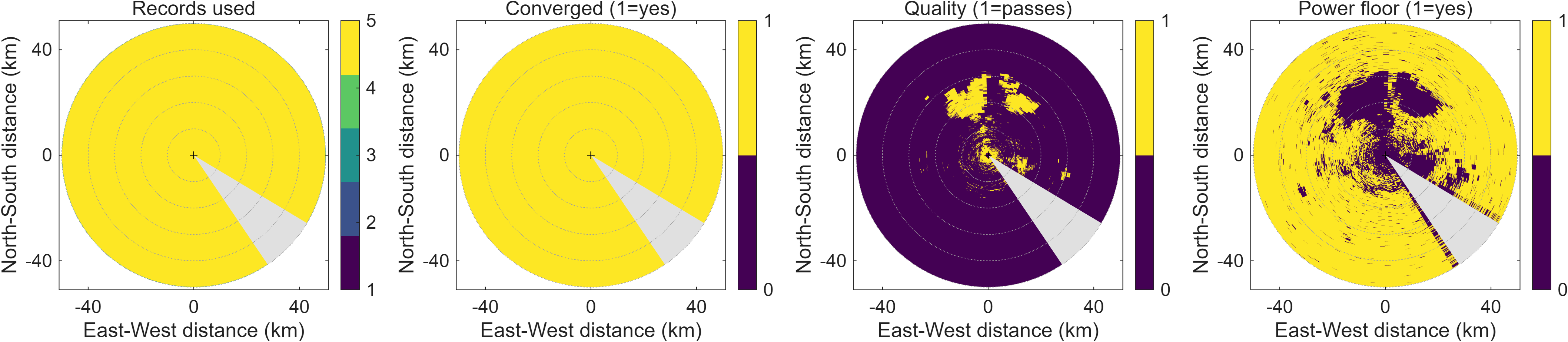}
  \caption{\blueadd{Moving-window support and quality indicators for the fully computed grid. From left to right, panels show the number $L_r$ of range records, optimizer convergence, the combined quality indicator, and numerical power-floor use. These indicators do not remove cells from estimation or from the moment PPIs; the separate, common angular exclusion is shown in light gray.}}
  \label{fig:mesewi_joint_L}
\end{figure*}

\blueadd{The moving processor evaluates all 134\,205 center cells in the analysis grid, and all fits satisfy the optimizer convergence criterion. Of these, 133\,745 use five records; the 460 centers adjoining the two range boundaries use three or four. Figure~\ref{fig:mesewi_joint_L} separates window support, numerical convergence, and quality indicators from the estimated fields. Numerical convergence alone does not establish reliable weather estimates in noise-dominated cells.}

\begin{figure*}[!t]
  \centering
  \includegraphics[width=0.87\textwidth]{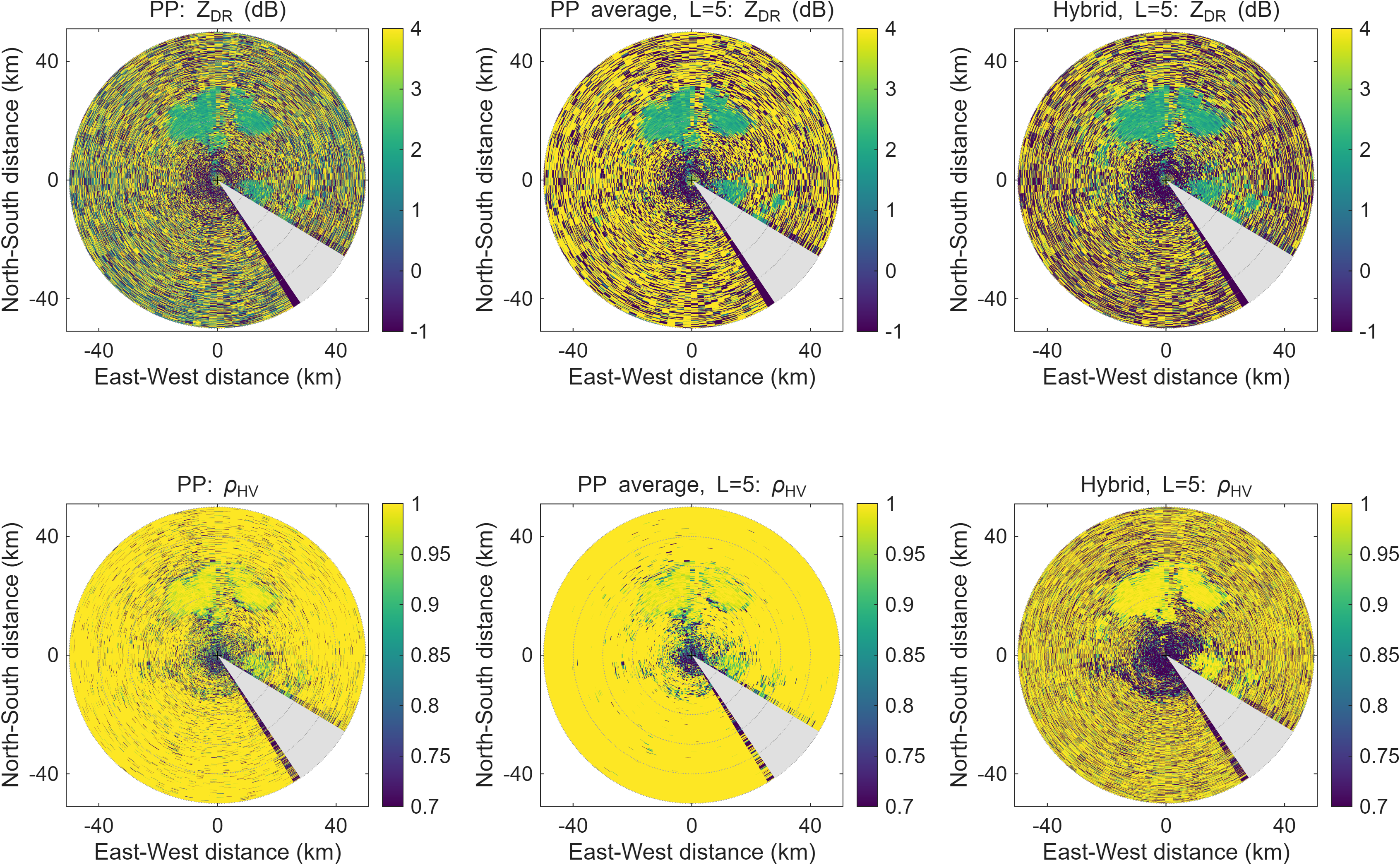}
  \caption{\blueadd{Polarimetric PPI comparison over the 0--50 km analysis grid outside the common sector exclusion. Columns show single-cell pulse-pair estimates, pulse-pair averages over the moving neighborhood, and the moving hybrid likelihood estimates. Rows show $Z_{DR}$ and $\rho_{HV}$. The window contains five range cells and contracts only at the range-grid boundaries. Color limits and displayed cells are identical across each row.}}
  \label{fig:PP_MLE_PPI_comparison}
\end{figure*}

\begin{figure*}[!t]
  \centering
  \includegraphics[width=0.87\textwidth]{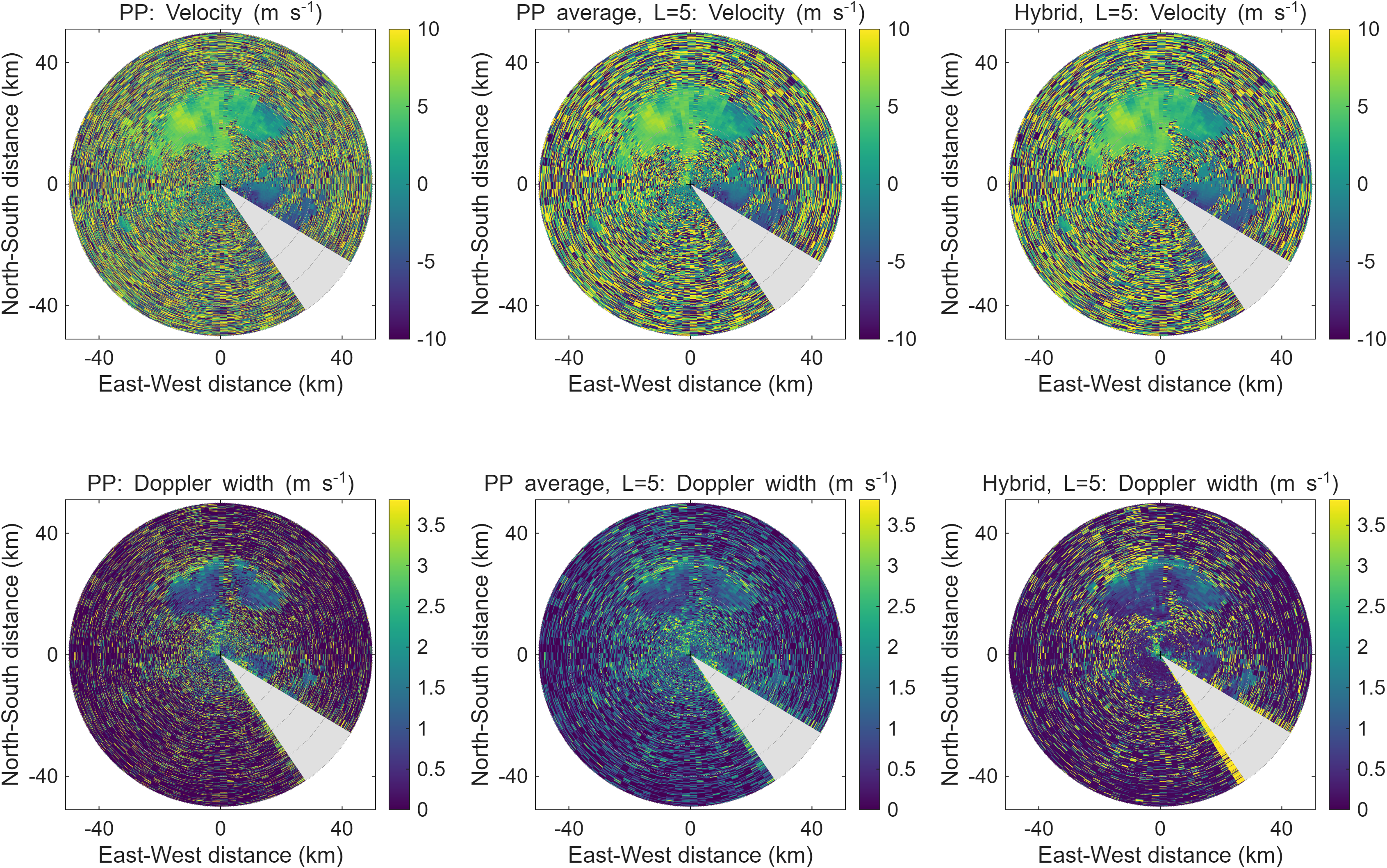}
  \caption{\blueadd{Doppler PPI comparison using the same moving neighborhoods and sector exclusion as the polarimetric comparison. Columns show single-cell pulse-pair processing, moving pulse-pair averaging, and the moving hybrid likelihood. Rows show radial velocity and Doppler width, both in m\,s$^{-1}$. All three processors use identical color limits for each variable. The velocity scale spans $-10$ to $10$ m\,s$^{-1}$; values outside this interval take the endpoint colors.}}
  \label{fig:PP_MLE_local_std_comparison}
\end{figure*}

\blueadd{Figure~\ref{fig:PP_MLE_PPI_comparison} shows that both moving processors retain the northern precipitation regions and their differential-reflectivity structure. Their copolar-correlation fields remain high in these regions. Figure~\ref{fig:PP_MLE_local_std_comparison} shows the corresponding velocity and width fields: the broad velocity pattern and the range dependence of Doppler width persist through moving processing. The PARSAX-affected sector is excluded from all three comparisons. Estimates outside the weather echoes are also displayed and require the separate quality indicators for interpretation; their spatial structure cannot establish precipitation-estimation accuracy. The measured comparison establishes the spatial behavior of the moving estimator; without an independent reference, smoother fields alone do not demonstrate smaller estimation error.}

\subsection{Assumptions on spectral shape}
\blueadd{The likelihood assumes a common Doppler spectrum shape for the H and V co-polar signals within each moving neighborhood. Precipitation with one dominant motion component is compatible with this assumption, whereas mixed components, residual clutter, and strong shear can produce model mismatch. Increasing the neighborhood size must therefore be assessed together with the resulting spatial averaging and range-record dependence. The measured PPIs provide a consistency comparison; a quantitative accuracy claim requires an independent reference or controlled data with known parameters.}

\section{Conclusion}\label{sec:conclusion}
\blueadd{A finite-record frequency-domain likelihood is formulated for AHV polarimetric weather radar. The model retains the alternating sample times and the H--V cross-covariance required to estimate polarimetric and Doppler moments jointly. Evaluating small frequency-bin covariance matrices reduces the cost relative to the full CGP likelihood. Retaining PP estimates of horizontal power and differential phase further limits the search to four parameters.}

\blueadd{The simulations show that the benefit depends on the radar variable and echo conditions. The hybrid estimator gives substantial improvements in Doppler width and copolar correlation for broad spectra at high SNR, while the low-SNR gain is less uniform. Adding likelihoods from short incoherent records improves the Doppler estimates more effectively than averaging record-wise estimates in the tested cases. At $M=16$, $L=32$, and 5 dB SNR, the hybrid velocity and width errors are approximately 48\% and 68\% smaller than those of PP averaging. The full CGP likelihood remains the accuracy reference under the assumed model; the Whittle and hybrid forms provide lower-cost alternatives rather than a general accuracy advantage over it.}

\blueadd{The measured-data application produces one estimate at every cell using a moving five-bin neighborhood. Matched PP and hybrid maps retain the precipitation structure and allow the effects of local averaging to be compared across the scan outside a common exclusion sector associated with the PARSAX obstruction. The output spacing remains unchanged, but the neighborhood broadens the range support and overlapping estimates are correlated. Dependence between neighboring range records also limits the direct use of independent-record variance scaling. The method is therefore most useful where the local weather parameters are approximately common and the single-component Doppler model is adequate. A radar processor can use these conditions, together with the required precision and available computation time, to choose between single-cell PP processing, local averaging, and a likelihood fit.}

\redadd{Extension to polarimetric phased arrays requires an additional assessment of the antenna response. The PHased Array Radar for Atmospheric Research (PHARA) project provides a relevant future setting \cite{PHARA_project}. Its application calls for measurements with scan-dependent polarization calibration and an assessment of residual leakage and H--V beam matching. Appreciable leakage would require an extended observation model. Derivatives of the finite-record covariance also offer a route to gradient-based optimization, whose accuracy and total processing time remain to be compared with the present Nelder--Mead implementation.}

\appendices
\section{Pulse-Pair Estimators}\label{Appendix_PP}
\blueadd{Using the channel sequences in \eqref{eq:stack}, define
\begin{equation}\label{eq:pp_corr}
\begin{aligned}
A_h&=\frac1N\sum_{n=0}^{N-1}|h_n|^2,&
A_v&=\frac1N\sum_{n=0}^{N-1}|w_n|^2,\\
B_h&=\frac1{N-1}\sum_{n=0}^{N-2}h_n^*h_{n+1},&
B_v&=\frac1{N-1}\sum_{n=0}^{N-2}(w_n)^*w_{n+1},\\
D&=\frac1N\sum_{n=0}^{N-1}h_n^*w_n,&
E&=\frac1{N-1}\sum_{n=0}^{N-2}h_{n+1}(w_n)^*.
\end{aligned}
\end{equation}
Let $\widehat S_h=A_h-\nu_h$, $\widehat S_v=A_v-\nu_v$, with a positive numerical floor when needed, and $\psi=\arg(DE^*)/2$. The power and phase estimates are
\begin{equation}\label{eq:pp_moments}
\begin{aligned}
\widehat P_h&=10\log_{10}\widehat S_h,\quad
\widehat Z_{DR}=10\log_{10}(\widehat S_h/\widehat S_v),\\
\widehat \mu_{fn}&=-\arg(De^{-j\psi})/(2\pi),\quad
\widehat\Phi_{DP}=-\psi .
\end{aligned}
\end{equation}
The phase sign follows the covariance convention in \eqref{eq:covseq}; conjugating the H--V convention reverses the reported differential phase. The measured-data processor uses this conjugate convention.

The temporal-decorrelation correction for copolar correlation is
\begin{equation}\label{eq:pp_rho}
\widehat\rho_{HV}
=\frac{|D|+|E|}
{2(\widehat S_h\widehat S_v)^{3/8}|B_hB_v|^{1/8}}.
\end{equation}
The main PP Doppler-width estimate uses the H-channel lag-two correlation:
\begin{equation}\label{eq:pp_width}
\widehat\sigma_{fn,02}
=\sqrt{\frac{\max\{0,-\log(|B_h|/\widehat S_h)\}}{8\pi^2}}.
\end{equation}
The additional PP $R_0/C_1$ curve uses
\begin{equation}\label{eq:pp_width_cross}
\begin{aligned}
\widehat c_1&=\frac{|D|+|E|}
{2\sqrt{\widehat S_h\widehat S_v}\widehat\rho_{HV}},\\
\widehat\sigma_{fn,0c1}
&=\sqrt{\frac{\max\{0,-\log\widehat c_1\}}{2\pi^2}}.
\end{aligned}
\end{equation}
These relations follow by substituting \eqref{eq:rho} into the corresponding lag magnitudes. In particular, the exponents in \eqref{eq:pp_rho} compensate the one-pulse loss of H--V correlation using the two-pulse same-channel correlations. Positive floors prevent undefined logarithms or divisions; the simulations cap $\widehat\rho_{HV}$ at one and apply the parameter clipping described in Section~\ref{subsec:optimization} when forming parameter vectors. This finite-sample treatment is part of the implemented comparison.}

\section{Theoretical Variance and Inverse Sensitivity}\label{Appendix_FIM}
\blueadd{For the proper complex Gaussian model, the Fisher-information entries are
\begin{equation}\label{eq:fim}
J_{ij}=\operatorname{Re}\operatorname{tr}
\left(\mathbf C^{-1}\mathbf C_i\mathbf C^{-1}\mathbf C_j\right),
\quad \mathbf C_i=\frac{\partial\mathbf C}{\partial\theta_i}.
\end{equation}
The derivatives use the fitted parameter units defined after \eqref{eq:cgp}; differential phase is therefore differentiated in degrees. This avoids a separate power-to-decibel or phase-unit Jacobian. Under independent identical records, $\mathbf J_L=L\mathbf J_1$.

For a scalar parameter $\alpha$, let $m(\alpha)=\mathbb E_\alpha[\widehat\alpha]$. Levin defines sensitivity as $m'(\alpha)/\operatorname{std}(\widehat\alpha)$ and gives \cite[eq.~(4)]{Levin1965}
\begin{equation}\label{eq:levin4}
\left(\frac1{\mathrm{sensitivity}}\right)^2
=\frac{\operatorname{var}(\widehat\alpha)}{[m'(\alpha)]^2}
\geq\frac1{J(\alpha)}.
\end{equation}
Thus the inverse-information quantity has a variance interpretation for a locally unbiased estimator, for which $m'(\alpha)=1$. More generally, it sets the inverse-sensitivity scale. In the multiparameter problem, the corresponding locally unbiased covariance reference is $\mathbf J^{-1}$, including the coupling to the other unknown parameters. For an estimator with mean vector $\mathbf m(\boldsymbol\theta)$ and Jacobian $\mathbf G=\partial\mathbf m/\partial\boldsymbol\theta^T$, the covariance inequality is
\begin{equation}\label{eq:biased_bound}
\operatorname{Cov}(\widehat{\boldsymbol\theta})
\succeq\mathbf G\mathbf J^{-1}\mathbf G^T.
\end{equation}
The plotted black reference is $\sqrt{[\mathbf J^{-1}]_{ii}}$. A finite-record estimator can fall below this line in standard deviation because its mean need not have unit slope with respect to the true parameter. Bias and RMSE must be considered together with that standard deviation. The full-CGP reference also does not assume that the approximate Whittle fit is efficient.}

\section{FFT Evaluation of the Likelihood}\label{Appendix_Likelihood_Computation}
\blueadd{For $d=0,\ldots,N-1$, fold the positive and negative lags of \eqref{eq:bin_terms} into
\begin{equation}\label{eq:fold}
w_\delta[d]=
\left(1-\frac dN\right)\rho[2d+\delta]
+\frac dN\rho[2(d-N)+\delta].
\end{equation}
Then $g_{\delta,k}=\operatorname{FFT}_N\{w_\delta\}[k]$. The second term has zero weight at $d=0$, so the zero lag is counted once. The identity follows because lags $d$ and $d-N$ have the same exponential on the $N$-point DFT grid. It gives the exact diagonal of $\mathbf F_N\mathbf T_\delta\mathbf F_N^H$ for the finite record. Only the neglect of off-diagonal frequency terms is approximate.

With $\Delta_k=a_kb_k-|c_k|^2>0$, one bin contributes
\begin{equation}\label{eq:small_ll}
-\log\Delta_k-
\frac{b_k|y_{H,k}|^2+a_k|y_{V,k}|^2
-2\operatorname{Re}(c_ky_{H,k}^*y_{V,k})}{\Delta_k}.
\end{equation}
This expression avoids a general matrix inverse. Known channel noise is included in $a_k$ and $b_k$ once. For records with unequal known noise powers, the same signal terms are reused and the noise is added separately for each record.}

\section*{Acknowledgment}
This research was supported by the National Growth
Fund through the Dutch 6G flagship project “Future Network
Services”.
\printbibliography
\par\bigskip
\raggedbottom
\begin{IEEEbiography}[{\includegraphics[width=1in,height=1.25in,keepaspectratio]{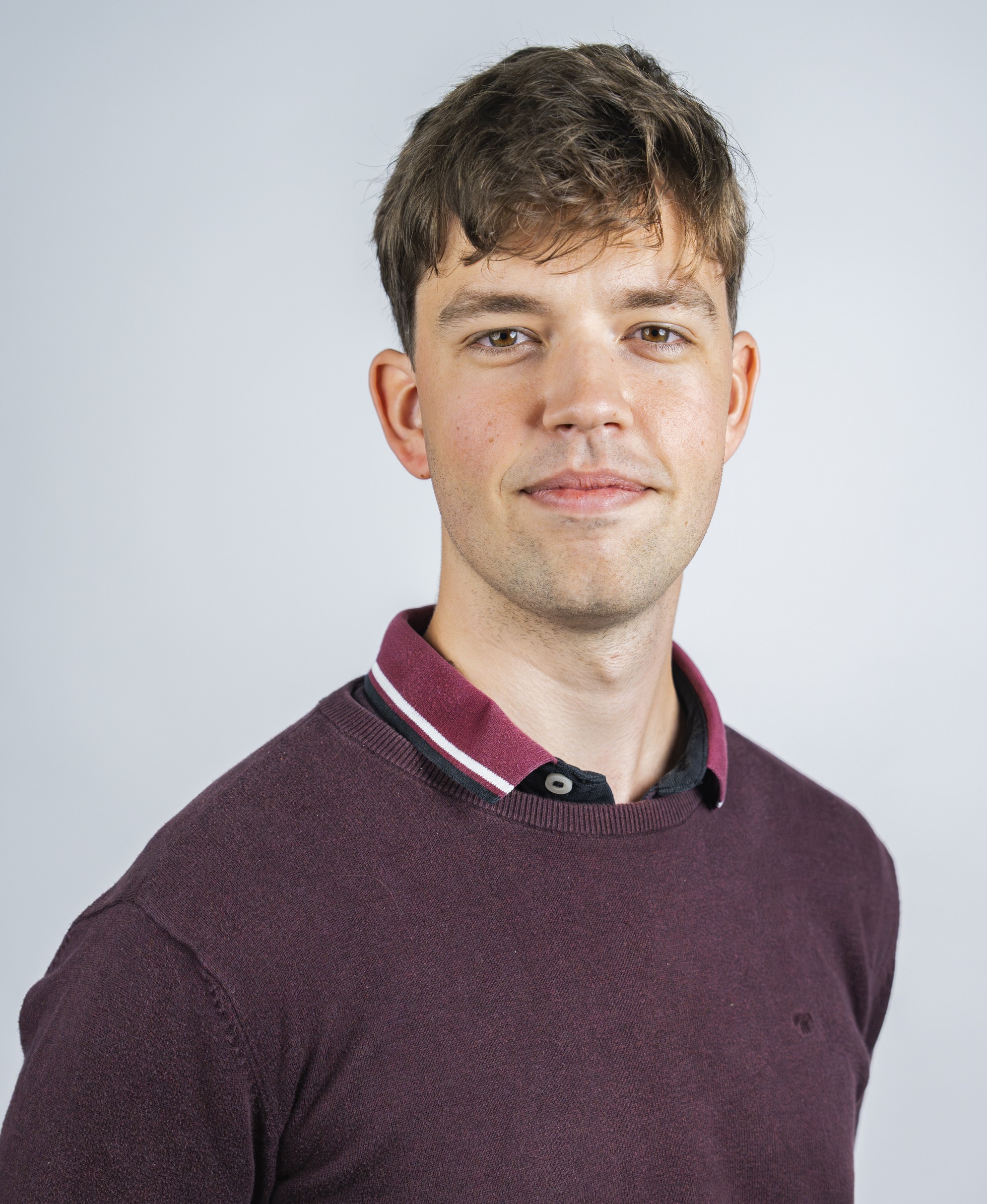}}]{Jonas Heylen}
received the B.Sc. degree in electrical and mechanical engineering from KU Leuven, Leuven, Belgium, in 2022, and the M.Sc. degree in electrical engineering from the Technical University of Denmark, Kongens Lyngby, Denmark, in 2024. During his master's program, he specialized in wireless engineering and completed an exchange semester at Delft University of Technology, Delft, The Netherlands. His master's thesis, carried out with imec, Belgium, concerned sensor-fusion algorithms for distributed radar networks. From September 2024, he was a researcher working on polarimetric phased arrays through an industrial collaboration between Robin Radar Systems and the Microwave Sensing, Signals and Systems group at Delft University of Technology within the Future Network Services project.
\end{IEEEbiography}
\begin{IEEEbiography}[{\includegraphics[width=1in,height=1.25in,keepaspectratio]{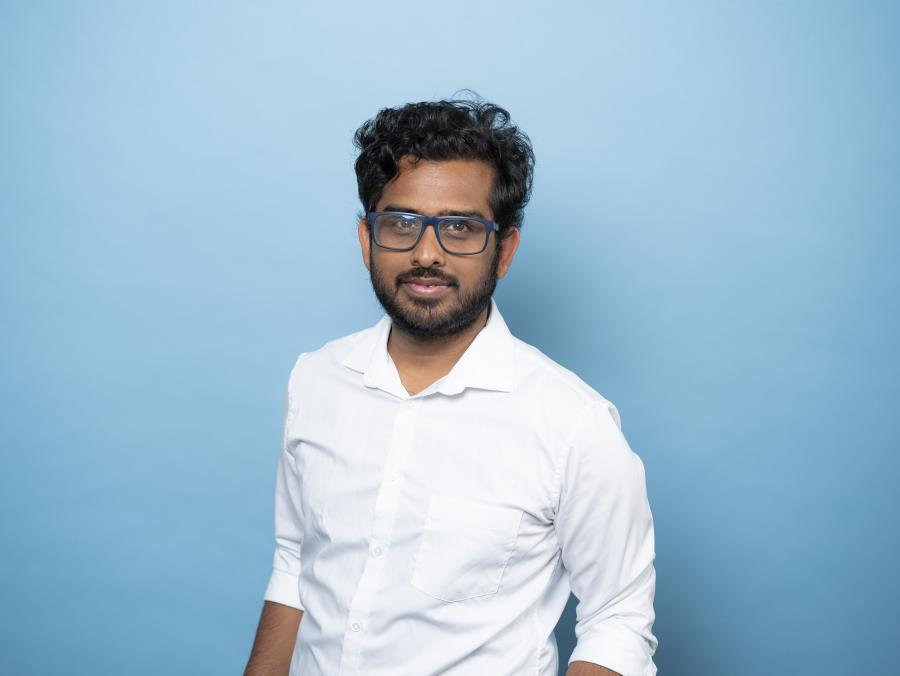}}]{Tworit Dash}
received the B.Tech. degree in instrumentation and electronics engineering from the College of Engineering and Technology, Bhubaneswar, India, in 2016, and the M.Sc. degree (cum laude) in electrical engineering and the Ph.D. degree from Delft University of Technology, Delft, The Netherlands, in 2020 and 2025, respectively. From 2016 to 2018, he worked on automotive calibration at Robert Bosch, India. He is a Postdoctoral Researcher with the Microwave Sensing, Signals and Systems group at Delft University of Technology. His research focuses on weather-radar signal processing, electromagnetic inverse problems, and atmospheric parameter retrieval using phased-array radar.
\end{IEEEbiography}
\begin{IEEEbiography}[{\includegraphics[width=1in,height=1.25in,keepaspectratio]{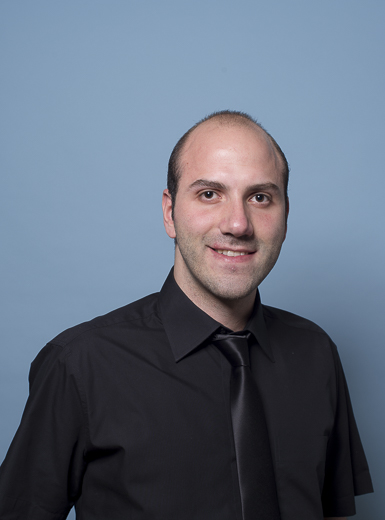}}]{Yanki Aslan}
received the B.Sc. degree in electrical and electronic engineering from Middle East Technical University, Ankara, Turkey, in 2014, and the M.Sc. and Ph.D. degrees in electrical engineering, both cum laude, from Delft University of Technology, Delft, The Netherlands, in 2016 and 2020, respectively. After postdoctoral research at Delft, he became an Assistant Professor with the Microwave Sensing, Signals and Systems section. His research concerns phased arrays for communication and sensing, including array optimization, multibeam antennas, front-end architectures, thermal management, and beamforming.
\end{IEEEbiography}
\begin{IEEEbiography}[{\includegraphics[width=1in,height=1.25in,keepaspectratio]{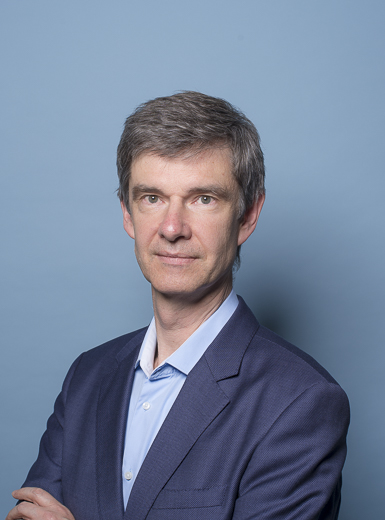}}]{Alexander Yarovoy}
(Fellow, IEEE) received the Diploma degree (Hons.) in radiophysics and electronics and the Candidate Phys. and Math. Sci. and Doctor Phys. and Math. Sci. degrees in radiophysics from Kharkov State University, Kharkiv, Ukraine, in 1984, 1987, and 1994, respectively.

In 1987, he joined the Department of Radiophysics, Kharkov State University, as a Researcher, where he became a Professor in 1997. From September 1994 to 1996, he was with the Technical University of Ilmenau, Ilmenau, Germany, as a Visiting Researcher. Since 1999, he has been with the Delft University of Technology, Delft, The Netherlands. Since 2009, he has been leading the Chair of Microwave Sensing, Systems and Signals. He has authored or coauthored more than 450 scientific or technical articles, four patents, and 14 book chapters. His main research interests are in high-resolution radar, microwave imaging, and applied electromagnetics (in particular, UWB antennas).

Dr. Yarovoy was a recipient of the European Microwave Week Radar Award for the paper that best advances the state of the art in radar technology in 2001 (together with L. P. Ligthart and P. van Genderen) and in 2012 (together with T. Savelyev). In 2010, together with D. Caratelli, he received the Best Paper Award from the Applied Computational Electromagnetic Society (ACES). He served as the General TPC Chair of the 2020 European Microwave Week (EuMW'20), the Chair and the TPC Chair of the Fifth European Radar Conference (EuRAD'08), and the Secretary of the First European Radar Conference (EuRAD'04). He also served as the Co-Chair and the TPC Chair of the Xth International Conference on GPR (GPR2004). He served as a Guest Editor for five special issues of the IEEE Transactions and other journals. Since 2011, he has been an Associate Editor of the International Journal of Microwave and Wireless Technologies. From 2008 to 2017, he served as the Director for the European Microwave Association (EuMA).
\end{IEEEbiography}

\end{document}